\documentclass[journal]{IEEEtran}
\usepackage{amsmath}
\usepackage{amsfonts}
\usepackage{amssymb}
\usepackage{bbm}
\usepackage{graphicx}
\usepackage{hyperref}
\usepackage{textcomp}
\usepackage{multirow}
\usepackage[linesnumbered,ruled]{algorithm2e}
\usepackage{amsthm}
\usepackage{amsopn}
\usepackage{url}
\usepackage{color}
\usepackage{bm}
\usepackage{verbatim}
\usepackage{enumerate}
\usepackage[short,nocomma]{optidef}
\usepackage{mathtools}
\usepackage{booktabs}
\usepackage[caption=false]{subfig}
\usepackage{array}
\usepackage{pifont}
\usepackage{threeparttable}
\usepackage{cite}
\usepackage{tikz}
\usepackage{makecell}
\usetikzlibrary{arrows.meta, positioning, calc, shapes.geometric, fit, backgrounds, decorations.pathreplacing}
\usepackage{fontawesome5}

\newtheorem{theorem}{Theorem}

\newtheorem{assumption}{Assumption}

\SetKwInput{KwInput}{Input}
\SetKwInput{KwOutput}{Output}

\begin{document}

\title{ORBIT: Online Robust Battery-Aware Scheduling for Collaborative VLM Inference over Solar-Powered LEO Satellite Networks}

\author{Junfei~Zhan,~\IEEEmembership{Student Member,~IEEE,}
Hanlin~Cai,~\IEEEmembership{Student Member,~IEEE,}
~Tengjiao~He~and~Ozgur~B.~Akan,~\IEEEmembership{Fellow,~IEEE}%
\thanks{J.~Zhan is with the Department of Computing, Imperial College London, London SW7 2AZ, U.K. (e-mail: j.zhan26@imperial.ac.uk). This work was done while J.~Zhan was with the Department of Electrical and Systems Engineering, University of Pennsylvania, Philadelphia, PA 19104 USA.}%
\thanks{H.~Cai and O.~B.~Akan are with the Centre for neXt Communications (CXC), Department of Engineering, University of Cambridge, CB2 1PZ Cambridge, UK (e-mails: \{hc663, oba21\}@cam.ac.uk).}%
\thanks{T.~He is with the College of Information Science and Technology, Jinan University, 510632 Guangzhou, China (e-mail: htj2018@jnu.edu.cn).}%
\thanks{O.~B.~Akan is also with the Centre for neXt Communications (CXC), Department of Electrical and Electronics Engineering, Ko\c{c} University, 34450 Istanbul, T\"{u}rkiye (e-mail: akan@ku.edu.tr).}%
}

\maketitle

\begin{abstract}

%
Future Low Earth Orbit (LEO) satellites will process imagery in orbit to deliver near-real-time analysis without downlinking raw data.
Vision-language models (VLMs) provide broad visual recognition through large-scale image-text pretraining, but their quality and resource costs vary across model scales.
More capable VLMs often require larger memory footprints and may not fit on one satellite.
Their collaborative execution must also contend with periodic eclipse, instantaneous power caps, and time-varying inter-satellite links.
These coupled constraints require a scheduler that coordinates split inference while preserving long-term operation.
We propose ORBIT (Online Robust Battery-Aware Inference Scheduling on Two Timescales), which combines hardware profiling with online Lyapunov scheduling.
Profiling identifies a compact set of deployable configurations, while the per-slot scheduler controls task admission, model tier, and serving mode from the current system state.
For any strictly cycle-feasible quality target, ORBIT satisfies the per-source constraints with an \(O(1/V)\) secondary total-quality gap to the best cycle-level zero-deficit comparator and \(O(V)\) average virtual-queue backlog.  The Lyapunov control weight \(V\) governs this trade-off.
We further establish a disturbance-aware cycle-level recovery condition for queue stability across zero-harvest eclipse intervals.
We calibrate all inference costs on a Jetson Orin NX using six VLMs from 2B to 7B parameters and evaluate ORBIT on real Starlink ephemeris traces.
The results characterize its availability-quality trade-off across varied energy, load, and connectivity conditions.
On the four-satellite mainline, ORBIT sustains the 7B split with 2.0\% downtime and satisfies the 5\% service-level agreement (SLA).
\end{abstract}

\begin{IEEEkeywords}
LEO satellites, collaborative VLM inference, model splitting, solar-powered edge computing, Lyapunov optimization, cycle-level stability.
\end{IEEEkeywords}
\IEEEpeerreviewmaketitle

\section{Introduction}\label{INTRO}

\begin{figure}[!t]
\centering
\includegraphics[width=\columnwidth]{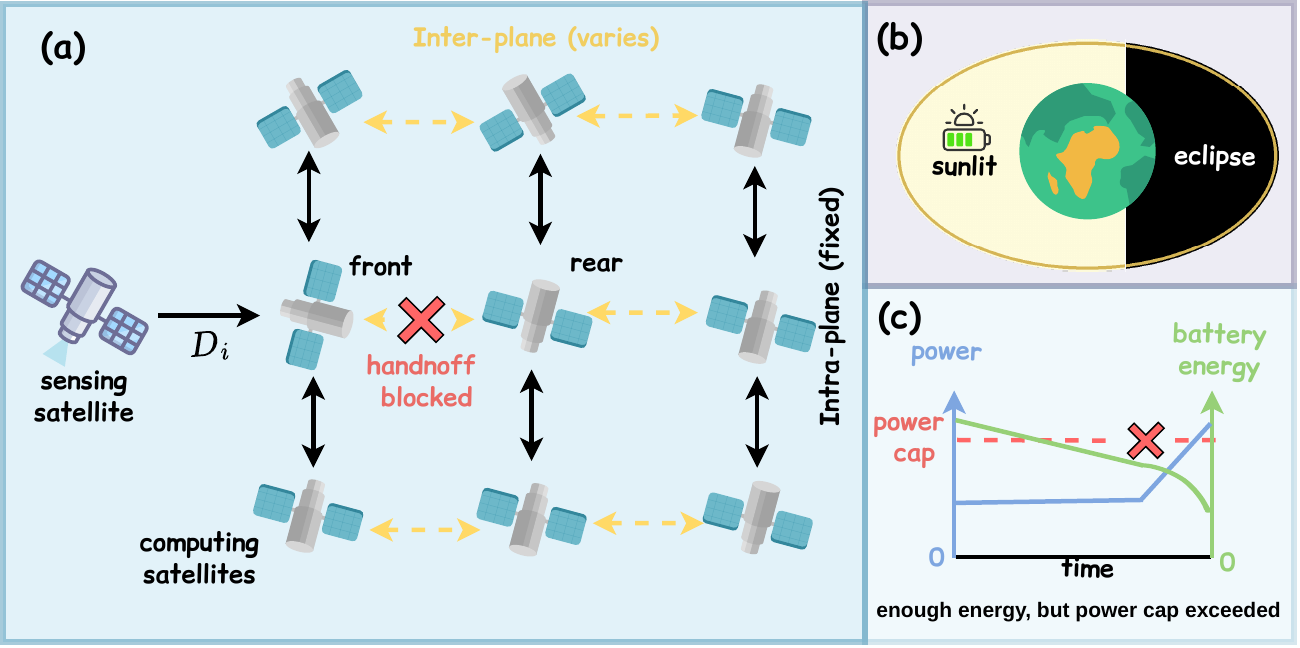}
\caption{Three constraints on collaborative VLM inference in LEO.  Time-varying inter-satellite links affect split handoffs, eclipse interrupts solar input, and the power cap limits task admission.}
\label{fig:challenges}
\end{figure}

Low Earth Orbit (LEO) constellations are becoming large Earth-observation infrastructures that continuously image the planet~\cite{denby2020orbital}.
Their growing observation volume must pass through limited satellite-to-ground bandwidth and short contact windows.
Downlinking every image for ground processing is therefore impractical.
Missions such as disaster monitoring, target detection, and early warning also require results before the conventional downlink-and-process pipeline can provide them.
These constraints motivate processing observations in orbit~\cite{Furano2020AI, li2026enabling}.
%
%
Existing on-orbit analysis has largely relied on convolutional neural networks trained for predefined tasks~\cite{Giuffrida2022OnboardCNN}.
Long-duration missions increasingly require broader semantic interpretation across diverse scene categories without repeated model updates.

Vision-language models (VLMs) offer this capability through large-scale image-text pretraining.
They associate visual features with language descriptions and can recognize categories absent from task-specific training data~\cite{radford2021learning}.
Their memory and computation demands, however, exceed the resources of many satellites.
Sensing satellites carry imaging payloads with limited computing capacity, while dedicated computing satellites host artificial intelligence (AI) accelerators.
Even these accelerators may not hold the largest VLMs in memory~\cite{Lyu2025JSAC}.
Collaborative inference addresses this limit by partitioning a VLM across satellites and transferring intermediate activations over inter-satellite links (ISLs).
This approach has been studied on terrestrial edge devices~\cite{Xu2024DeViT, Dai2025CoopDNN} and LEO constellations~\cite{Yao2025LEOEdge}.

Collaborative inference in LEO is governed by three structural constraints, as shown in Fig.~\ref{fig:challenges}.
First, orbital motion changes inter-satellite connectivity over time~\cite{Yi2025FSO}.
An observation upload or the handoff between split stages can proceed only while the required path is available.
Second, solar input falls to zero during eclipse~\cite{zeng2026unseen}.
The battery must then support both the platform and inference workload, which couples current scheduling decisions with future service capacity.
Third, the spacecraft imposes an instantaneous power cap.
Inference shares this limit with the platform load, and its peak draw can exceed its average.
An energy-feasible task may therefore remain infeasible under the power cap~\cite{Mao2017MEC, Mei2023Offloading, Khoshsirat2024DecentralizedEH}.


These constraints make continuous operation a primary requirement rather than an additional objective.
Unlike terrestrial servers, satellites cannot be readily repaired or replaced after a power or thermal failure.
The scheduler must therefore select observations and model tiers without compromising long-term operation.
It must also decide whether each model runs on one satellite or is split across two satellites.
These decisions are coupled over time because current energy use reduces the energy available in later slots, while a split execution reserves a second satellite for its rear stage.
They must be made online because observations arrive randomly and future system states are not fully known.
Each decision must also satisfy the instantaneous power cap before a task is admitted.
This requirement cannot be verified from average energy consumption alone because an inference can produce a short power peak above the bus limit.
Formally, we maximize long-term max-min inference quality across sensing sources under energy, peak-power, and connectivity constraints.


To address these challenges, this paper proposes ORBIT (Online Robust Battery-Aware Inference Scheduling on Two Timescales), a framework for stable collaborative VLM inference under dynamic connectivity, intermittent energy supply, and peak-power constraints.
Its offline stage profiles candidate VLMs, removes dominated configurations, and fixes a feasible deployment.
Given this deployment, a lightweight Lyapunov scheduler selects task admissions, model tiers, and serving modes in each slot using the current system state~\cite{neely2010stochastic}.
Per-source quality-deficit queues enforce a feasible max-min quality target, while the drift penalty improves total delivered quality.
A conventional drift argument based on a one-slot feasibility condition does not directly capture an eclipse interval, during which solar energy remains zero.
ORBIT therefore uses an orbit-level Lyapunov drift analysis to characterize queue recovery over each complete cycle.
Hardware-calibrated peak-power bounds allow the scheduler to verify power feasibility before admitting each task.

The main contributions are as follows.

\begin{itemize}
    \item[C1] \textbf{Problem formulation.} We formulate energy-aware collaborative VLM inference over solar-powered LEO networks.  The formulation jointly captures two-stage model splitting, time-varying ISLs, eclipse-driven energy intermittency, instantaneous power caps, and max-min quality fairness.
    \item[C2] \textbf{Profiling-guided deployment and online scheduling.} Hardware profiling identifies Pareto-efficient VLM configurations and supplies their measured energy and power costs.  ORBIT fixes a feasible deployment before operation and schedules task admission, model tier, and serving mode online.
    \item[C3] \textbf{Theoretical guarantees.} For any strictly cycle-feasible max-min quality target, we prove mean-rate constraint satisfaction, an $O(1/V)$ secondary total-quality gap to the best cycle-level zero-deficit comparator, and $O(V)$ virtual-queue backlog.  We further quantify the cycle-level disturbance margin that preserves these guarantees through eclipse.
    \item[C4] \textbf{Measurement-grounded evaluation.} We calibrate the simulator by profiling six VLMs from 2B to 7B on a Jetson Orin NX and measuring a two-process split of the 7B model.  Experiments on real Starlink ephemeris traces show that ORBIT reaches the availability target with less battery capacity than the evaluated baselines and attains the highest max-min quality among policies satisfying the mainline SLA.  Orbit-scale lookahead remains below its fairness while requiring substantially more decision time.
\end{itemize}


\section{Related Works}\label{RWORKS}
%
Our research overlaps with works that (i) schedule AI inference on energy-harvesting (EH) edge devices, (ii) split large models across nodes for collaborative inference, and (iii) apply Lyapunov optimization to online resource management.

%

\begin{table*}[!t]
    \centering
    \small
\caption{A comparison of related works.}
\label{LR_Comp}
    \begin{threeparttable}
    \begin{tabular}{|c|c|c|c|c|c|c|c|c|} \hline
         \textbf{Ref.} & \textbf{\begin{tabular}{@{}c@{}}Energy \\ Harvesting\end{tabular}} & \textbf{\begin{tabular}{@{}c@{}}Model \\ Splitting\end{tabular}} & \textbf{\begin{tabular}{@{}c@{}}Activation \\ Handoff\end{tabular}} & \textbf{\begin{tabular}{@{}c@{}}Power Cap \\ Constraint\end{tabular}} & \textbf{\begin{tabular}{@{}c@{}}Online \\ Algorithm\end{tabular}} & \textbf{\begin{tabular}{@{}c@{}}Max-Min \\ Quality\end{tabular}} & \textbf{\begin{tabular}{@{}c@{}}LEO \\ Satellite\end{tabular}} & \textbf{\begin{tabular}{@{}c@{}}VLM\end{tabular}} \\ \hline
         \cite{Mao2017MEC, Xu2025EdgeLLM} & & & & & & & & \\ \hline
         \cite{Mei2023Offloading, Khoshsirat2024DecentralizedEH} & \checkmark & \checkmark & & & \checkmark & & & \\ \hline
         \cite{Luo2025SolarEdge} & \checkmark & & & & \checkmark & & & \\ \hline
         \cite{Cheng2025TVT, Tang2024JSAC, Zhou2024MobilitySEC, Huang2025RobustLyapunov} & & & & & \checkmark & & \checkmark & \\ \hline
         \cite{Yao2025LEOEdge, Sun2026TVT, Zheng2024JSAC, Chen2025LEOUAV, Wu2026TVT} & & & & & & & \checkmark & \\ \hline
         \cite{Xu2024DeViT, Lyu2025JSAC, Dai2025CoopDNN, Duan2024EdgeShard} & & \checkmark & & & & & & \\ \hline
         \cite{chen2026spacemoe, zhang2026communication} & & \checkmark & \checkmark & & & & \checkmark & \\ \hline
         \cite{Zhan2026EdgeVLMEnergy} & & & & & & & & \checkmark \\ \hline
         \cite{He2026LDDPG} & & & & & \checkmark & & & \\ \hline
         {\bf Our Work} & \checkmark & \checkmark & \checkmark & \checkmark & \checkmark & \checkmark & \checkmark & \checkmark \\ \hline
    \end{tabular}
    \end{threeparttable}
\end{table*}
\subsection{EH-Aware Edge AI Scheduling}\label{RW_EHA}
Most research on EH-aware scheduling targets terrestrial edge devices, where a fluctuating energy supply governs the scheduling of computation tasks.
Mei et al.~\cite{Mei2023Offloading} and Luo et 
al.~\cite{Luo2025SolarEdge} schedule computation tasks on solar-powered edge servers under such a fluctuating supply, 
and Khoshsirat et al.~\cite{Khoshsirat2024DecentralizedEH} extend this line of work to decentralized large language model (LLM) inference.
A LEO satellite differs in the periodicity of its supply.  Its solar input follows deterministic orbital mechanics rather than atmospheric conditions, dropping to exactly zero for a predictable fraction of every orbit.  
A scheduler can therefore plan for the outage, and because the outage is guaranteed, it must.
On the LEO side, a growing body of research schedules computation under energy constraints, spanning offloading and resource allocation over the changing topology~\cite{Zhou2024MobilitySEC, Chen2025LEOUAV, Zheng2024JSAC}, service deployment, caching, and satellite-ground cooperation~\cite{Tang2024JSAC, Yao2025LEOEdge, Sun2026TVT, Wu2026TVT}, and satellite-terrestrial scheduling with per-slot battery evolution~\cite{Cheng2025TVT}.
Across these works, however, energy is the only resource that enters the model, rarely taking instantaneous power into account together.
%
Energy and power are not interchangeable.  Energy budgets what a schedule may spend in total, while power decides whether a single instant of draw is safe.  
In this setting, one instant above the bus ceiling triggers a protective shutdown, no matter how much charge the battery still holds. Hence, an energy-only schedule might be certified by the model, only to be rejected by the hardware. 
A scheduler for this setting must therefore treat instantaneous power as a first-class constraint and verify the worst-case power cap before task admission.
\subsection{Collaborative Inference and Model Splitting}\label{RW_SPLIT}
On terrestrial edge devices, collaborative inference by model splitting is well established.
DeViT~\cite{Xu2024DeViT} decomposes large VLMs for collaborative inference, EdgeShard~\cite{Duan2024EdgeShard} partitions LLMs across heterogeneous devices, Dai et al.~\cite{Dai2025CoopDNN} jointly optimize device placement and model partitioning with an online algorithm, Tpi-LLM~\cite{Li2025TpiLLM} serves 70B-scale LLMs via tensor parallelism.
Alongside splitting, EdgeLLM~\cite{Xu2025EdgeLLM} accelerates on-device inference with speculative decoding, and Prism~\cite{zhan2026prism} offloads LLM inference across the cloud-edge hierarchy.
Recent hardware measurements show that edge VLM energy is governed mainly by inference time and generated output length rather than visual-token processing alone~\cite{Zhan2026EdgeVLMEnergy}.
This result motivates measured configuration costs, but it does not address collaborative execution or online scheduling.
%
%

Split inference has recently reached the satellite domain.
Zhang et al.~\cite{zhang2026communication} split an LLM across LEO satellites and minimize its inference delay, and SpaceMoE~\cite{chen2026spacemoe} outlines distributed mixture-of-experts inference over satellite networks.
%
%
Both target LLMs, whereas our work targets VLMs.  In a VLM inference, a vision encoder first converts the input image into visual tokens, which enter the language backbone as a long input sequence.  The resulting sequence can be far longer than a typical text prompt, and per-inference consumption can therefore exceed that of an LLM.  Neither work, however, goes beyond a single split inference or decides when to run, which model tier to serve, or whether the rear stage can still execute when the handoff is due.  These operational questions are exactly where our work begins.
\subsection{Lyapunov Optimization for Online Resource Management}\label{RW_LYAP}
Lyapunov optimization turns long-term constrained problems into lightweight per-slot decisions~\cite{neely2010stochastic}, and has served online control across wireless resource allocation~\cite{Georgiadis2006Resource}, edge-cloud migration~\cite{Urgaonkar2015Dynamic}, and mobile edge computing (MEC)~\cite{He2026LDDPG}.
A conventional one-slot guarantee relies on a comparison policy with negative expected queue increments in each slot.
In the LEO domain, Huang et al.~\cite{Huang2025RobustLyapunov} used input-to-state stability (ISS) to accommodate temporary violations caused by bursty traffic or intermittent connectivity.
Their disturbance is stochastic and occasional, and their result covers a single class of routing queues.
Eclipse instead removes the energy supply for a predictable fraction of every orbit.  Our analysis therefore replaces the one-slot condition with an orbit-level energy and service surplus.
%
%

%

\subsection{Discussion}\label{RW_DISC}
Table~\ref{LR_Comp} identifies three requirements that have not been studied jointly.
An admitted task must remain within the instantaneous power cap, preserve sufficient battery energy, and reserve a reachable satellite for any rear stage.
These requirements are coupled because one admission decision affects all three resources.
ORBIT captures this coupling in a unified online optimization framework.
%

\section{System Model and Problem Formulation}\label{SYSMODEL}

\begin{figure}[!t]
\centering
\includegraphics[width=\columnwidth]{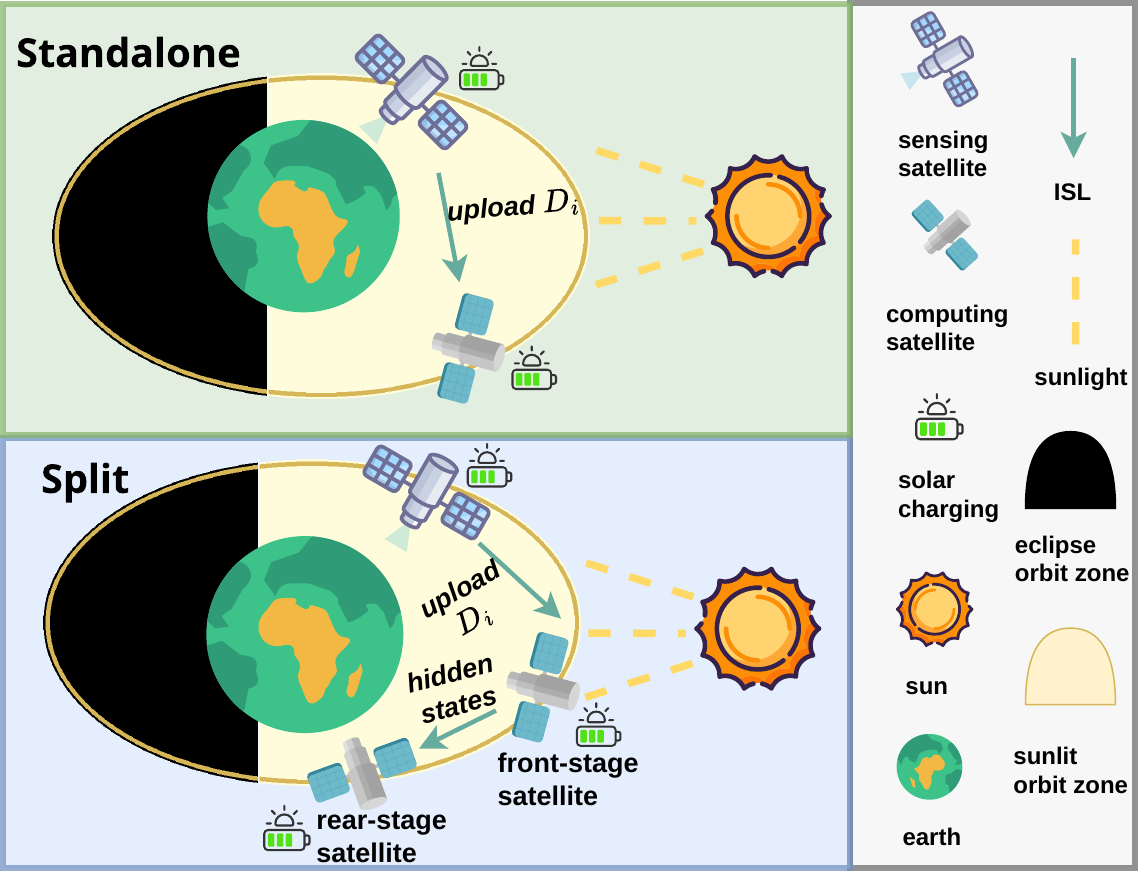}
\caption{Standalone and split VLM inference.  The split pipeline forwards intermediate activations over an ISL.}
\label{fig:system_overview}
\end{figure}

We consider an LEO constellation in which sensing satellites capture Earth-observation images and computing satellites analyze them with VLMs.
As shown in Fig.~\ref{fig:system_overview}, a task runs either on one computing satellite or through a two-satellite split pipeline.
Table~\ref{notationTable} summarizes the main notation.

%

%
\begin{table}[!t]
\footnotesize
\centering
\caption{\label{notationTable}Summary of main notation.}
\begin{tabular}{@{}lp{5.4cm}@{}}
\toprule
\multicolumn{2}{@{}l}{\textbf{Sets}} \\
\midrule
$\mathcal{T}$, $\tau$ & Set of time slots; slot duration. \\
$\mathcal{S}$, $\mathcal{I}$ & Set of computing satellites; set of sensing satellites (sources). \\
$\mathcal{M}$ & VLM configurations, $\mathcal{M} = \mathcal{M}_S \cup \mathcal{M}_F \cup \mathcal{M}_R$ (standalone, front stage, rear stage). \\
$\varphi(\cdot)$ & Mapping from each front stage to its rear stage. \\
\midrule
\multicolumn{2}{@{}l}{\textbf{Parameters}} \\
\midrule
$\lambda_i$, $D_i$ & Arrival probability and data size of source $i$ tasks. \\
$g_i^t$ & Task-generation indicator of source $i$ in slot $t$. \\
$\ell_{is}^t$, $\ell_{ss'}^t$ & ISL connectivity indicators. \\
$C_{is}^t$ & ISL capacity from source $i$ to satellite $s$. \\
$\delta_s^t$ & Sunlit indicator of satellite $s$ at slot $t$. \\
$B_s^{\max}$, $R_s^{\max}$ & Battery and memory capacities of satellite $s$. \\
$P_s^{\text{cap}}$, $P_{\text{base}}$ & Power bus ceiling; platform baseline power. \\
$\mathbb{E}[E_{im}]$, $\mathbb{E}[T_{im}]$ & Expected inference energy and latency of $(i,m)$. \\
$\hat{P}_{im}^{\text{CP}}$ & Calibrated peak power bound of $(i,m)$. \\
$P_s^{\text{solar}}$, $\omega_s^t$ & Panel power in sunlight; solar energy harvested at slot $t$. \\
$U^{\text{tgt}}$, $V$ & Quality target per generated task; Lyapunov control weight. \\
$N_{im}$, $h$ & Occupied slots; activation handoff time. \\
$Q_{im}$, $R_m$ & Inference quality of $(i,m)$; memory footprint of $m$. \\
\midrule
\multicolumn{2}{@{}l}{\textbf{Decision and state variables}} \\
\midrule
$y_{sm}$ & Configuration $m$ is deployed on satellite $s$. \\
$\alpha_{is}^t$ & Task of source $i$ is uploaded to satellite $s$ at slot $t$. \\
$x_{ism}^t$ & Task of source $i$ starts on $(s,m)$ at slot $t$. \\
$z_{ism}^t$, $b_s^t$ & Execution indicator; battery level. \\
$q_i^t$, $e_s^t$ & Quality delivered to source $i$; inference energy drawn by satellite $s$ at slot $t$. \\
\bottomrule
\end{tabular}
\end{table}
\subsection{Network Model}\label{SM_NET}
The system operates over $|\mathcal{T}|$ slots of duration $\tau$.
The constellation contains computing satellites $\mathcal{S}$ and sensing satellites $\mathcal{I}$.
Both types carry solar panels, rechargeable batteries, and communication modules.
%
Sensing satellites carry imaging payloads, while each computing satellite $s\in\mathcal{S}$ carries an AI accelerator with battery capacity $B_s^{\max}$ and memory capacity $R_s^{\max}$.
%
Each sensing satellite $i \in \mathcal{I}$, referred to as a source,
generates at most one observation task per slot, with generation probability
$\lambda_i$ and data size $D_i$.
Let $g_i^t \in \{0,1\}$ indicate whether source $i$ generates a new
observation task in slot $t$. Since Earth observation tasks are
time-sensitive and sensing satellites do not maintain task buffers,
a newly generated task must be admitted for processing in its generation
slot. Otherwise, it is discarded at the end of that slot.

%
%
A sensing satellite and a computing satellite may occupy the same or different orbital planes.
Laser ISLs follow the standard +Grid topology~\cite{Huang2025RobustLyapunov, Yi2025FSO}.
Each satellite maintains two fixed intra-plane links and two time-varying inter-plane links.
Laser ISLs provide line-of-sight channels with negligible multipath, for which we use the free-space path-loss model~\cite{Yi2025FSO}.
%
%
The endpoints $u,v\in\mathcal{I}\cup\mathcal{S}$ may be sensing or computing satellites.
%
The received signal-to-noise ratio (SNR) of ISL $(u,v)$
at slot $t$ is
\begin{eqnarray}\label{channel_gain}
\text{SNR}_{uv}^t =
\frac{P_{\text{tx}} \, G_{\text{tx}} \, G_{\text{rx}}}
{k_B \, T_{\text{sys}} \, W}
\cdot
\left(\frac{c}{4\pi f \, d_{uv}^t}\right)^2,
\end{eqnarray}
where $P_{\text{tx}}$ is the transmit power, and
$G_{\text{tx}}$ and $G_{\text{rx}}$ are the transmit and receive
antenna gains, respectively. $k_B$ is the Boltzmann constant,
$T_{\text{sys}}$ is the system noise temperature, $W$ is the bandwidth,
$c$ is the speed of light, $f$ is the carrier frequency, and
$d_{uv}^t$ is the distance between satellites $u$ and $v$ at slot $t$.
Let $\ell_{uv}^t\in\{0,1\}$ indicate whether an ISL exists
between satellites $u$ and $v$ at slot $t$.
The indicator is computed offline from orbital ephemeris.
The capacity of link $(u,v)$ in slot $t$ is given by
\begin{eqnarray}\label{link_capacity}
C_{uv}^t =
\begin{cases}
W \log_2\!\left(1+\text{SNR}_{uv}^t\right), & \text{if } \ell_{uv}^t=1,\\
0, & \text{otherwise}.
\end{cases}
\end{eqnarray}

\subsection{VLM Configuration and Deployment}\label{SM_VLM}
We consider VLMs whose transformer backbones contain structurally identical blocks.
A model can therefore run whole on one satellite, or be split by block depth into a front stage and a rear stage that run on two satellites in sequence.
Each configuration $m\in\mathcal{M}$ pairs a candidate VLM $v_m$ with a serving mode $w_m \in \{\text{standalone}, \text{front stage}, \text{rear stage}\}$.
The serving modes partition the configuration set as $\mathcal{M}=\mathcal{M}_S\cup\mathcal{M}_F\cup\mathcal{M}_R$.
A standalone configuration $m \in \mathcal{M}_S$ runs a full model on one satellite.  A front-stage configuration $m \in \mathcal{M}_F$ runs the first $L_m$ blocks, 
and a rear-stage configuration $m \in \mathcal{M}_R$ runs the remaining blocks.
A pairing function $\varphi\!: \mathcal{M}_F \!\to\! \mathcal{M}_R$ maps each front stage to its rear stage.
Because the blocks have the same hidden dimension, the transferred activation size is independent of the split depth~\cite{zhang2026communication}.
We denote the corresponding handoff latency by $h$.

Let $y_{sm}=1$ if satellite $s$ hosts configuration $m$, and $y_{sm}=0$ otherwise.
The deployment remains fixed over the planning horizon, and a satellite may host multiple configurations.
The deployed set is limited by the memory budget
\begin{eqnarray}\label{C9}
\sum_{m \in \mathcal{M}} y_{sm} \cdot R_m \leq R_s^{\max}, \quad
\forall s \in \mathcal{S},
\end{eqnarray}
where $R_m$ is the memory footprint of configuration $m$.  
A front stage is useful only if its rear stage is deployed on the same satellite or elsewhere in the constellation.  Accordingly,
\begin{eqnarray}\label{C_deploy_pipe}
y_{sm} \leq \sum_{s' \in \mathcal{S}} y_{s',\varphi(m)}, \quad
\forall s \in \mathcal{S},\, \forall m \in \mathcal{M}_F.
\end{eqnarray}

Each source generates one task type, such as a land-cover category.  Consequently, inference costs and quality depend on the pair $(i,m)$.
For every pair, the expected inference energy $\mathbb{E}[E_{im}]$, the expected inference latency $\mathbb{E}[T_{im}]$, the calibrated peak power bound $\hat{P}_{im}^{\text{CP}}$, and the inference quality $Q_{im}$ are known constants.  
The bound $\hat{P}_{im}^{\text{CP}}$ caps the instantaneous power draw of one inference.
A task occupies its host for a whole number of slots.  
For standalone and rear-stage configurations, $N_{im} = \lceil \mathbb{E}[T_{im}] / \tau \rceil$.  
A front stage also transfers its activations to the rear stage over an ISL.
It therefore occupies $N_{im}=\lceil(\mathbb{E}[T_{im}]+h)/\tau\rceil$ slots for $m\in\mathcal{M}_F$.
Inference quality is credited only when the final inference result is produced.  
Therefore, we set $Q_{im} = 0$ for $m \in \mathcal{M}_F$, and $Q_{im}$ equals the full pipeline inference accuracy for $m \in \mathcal{M}_S \cup \mathcal{M}_R$.

%
\subsection{Task Offloading and Scheduling}\label{SM_SCHED}
%
A task is first uploaded to a computing satellite and then served by a standalone configuration or a split pipeline.

Let $\alpha_{is}^t \in \{0,1\}$ denote whether the task generated by sensing satellite $i$ in slot $t$ is uploaded to computing satellite $s$ within the same slot.  
Each arriving task can be uploaded to at most one computing satellite, and the upload must complete within the generation slot:
\begin{eqnarray}\label{C3a}
\sum_{s \in \mathcal{S}} \alpha_{is}^t \leq g_i^t, \quad \forall i \in \mathcal{I},\, t \in \mathcal{T},
\end{eqnarray}
The input data must be uploaded within the generation slot:
\begin{eqnarray}\label{C3b}
\alpha_{is}^t \cdot D_i \leq C_{is}^t \cdot \tau, \quad \forall i,\, s,\, t.
\end{eqnarray}
Let $x_{ism}^t \in \{0,1\}$ denote whether the task of source $i$ starts execution on satellite $s$ with configuration $m$ at slot $t$.  Execution requires the deployed weights:
\begin{eqnarray}\label{C4b}
x_{ism}^t \leq y_{sm}, \quad \forall i,\, s,\, m,\, t.
\end{eqnarray}
A standalone or front-stage execution starts only on the satellite that received the task:
\begin{eqnarray}\label{C5}
x_{ism}^t \leq \alpha_{is}^t, \quad \forall i,\, s,\, m \in \mathcal{M}_S \cup \mathcal{M}_F,\, t.
\end{eqnarray}
A rear stage receives intermediate activations over an ISL rather than raw data.  Its start is governed by the pipeline constraints at the end of this subsection.

Once started, a task runs without preemption for $N_{im}$ consecutive slots.  Let $z_{ism}^t \in \{0,1\}$ denote the execution indicator, which equals one exactly while the task of source $i$ occupies satellite $s$ under configuration $m$ in slot $t$:
\begin{eqnarray}\label{C6a}
z_{ism}^t = \sum_{t'=\max(1,\, t-N_{im}+1)}^{t} x_{ism}^{t'}, \quad \forall i,\, s,\, m,\, t,
\end{eqnarray}
The sum covers all starts whose execution windows include slot $t$.
Each computing satellite carries a single AI accelerator that executes one inference at a time.  It therefore runs at most one task per slot:
\begin{eqnarray}\label{C6b}
\sum_{i \in \mathcal{I}} \sum_{m \in \mathcal{M}} z_{ism}^t \leq 1, \quad \forall s \in \mathcal{S},\, \forall t \in \mathcal{T}.
\end{eqnarray}
Each generated task starts at most once, counting either a standalone execution or the front stage of a split execution:
\begin{eqnarray}\label{C2}
\sum_{s \in \mathcal{S}} \sum_{m \in \mathcal{M}_S \cup \mathcal{M}_F}
x_{ism}^t \leq g_i^t, \quad \forall i \in \mathcal{I},\, t \in \mathcal{T}.
\end{eqnarray}
A task that does not start in its generation slot is discarded.  Rear-stage starts are excluded because they belong to tasks already counted at their front stages.
Every accepted task finishes within the horizon:
\begin{eqnarray}\label{C11}
x_{ism}^t \cdot (t + N_{im} - 1) \leq |\mathcal{T}|, \quad \forall i,\, s,\, m,\, t.
\end{eqnarray}

Split execution adds three constraints.  First, a split task is served by exactly one front stage and one rear stage.  Hence, the total numbers of front and rear starts must match:
\begin{eqnarray}\label{C_pipe_couple}
\sum_{s} \sum_{t} x_{is,\varphi(m)}^t = \sum_{s} \sum_{t} x_{ism}^t,
\;\; \forall i \in \mathcal{I},\, m \in \mathcal{M}_F.
\end{eqnarray}
The equality matches the number of front-stage and rear-stage starts.
Second, the rear stage starts exactly $N_{im}$ slots after the front stage starts, once the front-stage computation and activation handoff are complete:
\begin{eqnarray}\label{C_pipe_prec}
x_{is',\varphi(m)}^{t'} \leq \sum_{s \in \mathcal{S}} x_{ism}^{t'-N_{im}},
\;\; \forall i,\, s',\, m \in \mathcal{M}_F,\, t'.
\end{eqnarray}
Third, the handoff crosses an ISL, where the two satellites must be connected at the handoff slot:
\begin{eqnarray}\label{C_pipe_isl}
x_{ism}^t + x_{is',\varphi(m)}^{t+N_{im}} \leq 1 + \ell_{ss'}^{t+N_{im}},
\nonumber \\
\forall i,\, s,\, s',\, m \in \mathcal{M}_F,\, t.
\end{eqnarray}
Thus, the selected rear-stage satellite must be reachable when the front stage completes.

\subsection{Energy Model}\label{SM_ENERGY}

Each computing satellite alternates between sunlight and eclipse.
Let $\delta_s^t\in\{0,1\}$ denote its sunlit state in slot $t$, as determined from two-line element (TLE) data.
The harvested energy is
\begin{eqnarray}\label{solar_model}
E_s^t = P_s^{\text{solar}} \cdot (1 + \epsilon_s^t) \cdot \tau \cdot \delta_s^t,
\end{eqnarray}
where $P_s^{\text{solar}}$ is the average electrical power delivered in sunlight and $\epsilon_s^t\sim\mathcal{N}(0,\sigma_\eta^2)$ models relative variations in panel output.

The battery stores the harvested energy subject to its capacity:
\begin{eqnarray}\label{C7a}
0 \leq \omega_s^t \leq E_s^t, \quad \forall s,\, t, \\
\label{C7b}
b_s^t + \omega_s^t \leq B_s^{\max}, \quad \forall s,\, t,
\end{eqnarray}
where $\omega_s^t$ is the energy actually stored and $b_s^t$ is the battery level at the start of slot $t$.

The platform baseline $P_{\text{base}}$ covers sensing, communication, and attitude control in every slot.
The battery evolves as
\begin{eqnarray}\label{C7c}
b_s^{t+1} = b_s^t + \omega_s^t - \sum_{i,m} z_{ism}^t \cdot \frac{\mathbb{E}[E_{im}]}{N_{im}} - P_{\text{base}}\,\tau, \quad \forall s,\, t.
\end{eqnarray}
Inference and the platform load must fit within the available energy in every slot, and the battery level never goes negative:
\begin{eqnarray}\label{C7d}
\sum_{i,m} z_{ism}^t \cdot \frac{\mathbb{E}[E_{im}]}{N_{im}} + P_{\text{base}}\,\tau \leq b_s^t + \omega_s^t, \quad \forall s,\, t, \\
\label{C7e}
b_s^t \geq 0, \quad \forall s,\, t.
\end{eqnarray}
Constraint~\eqref{C7d} states the per-slot energy feasibility enforced by the online scheduler.
If the stored energy cannot cover even the platform load, the platform sheds its load and recharges before resuming operation.  Such slots are counted as downtime in the evaluation.

The power bus imposes an instantaneous cap.  The platform baseline and the inference peak draw from the same bus:
\begin{eqnarray}\label{C8}
P_{\text{base}} + \sum_{i,m} z_{ism}^t \cdot \hat{P}_{im}^{\text{CP}} \leq P_s^{\text{cap}}, \quad \forall s,\, t,
\end{eqnarray}
where $P_s^{\text{cap}}$ is the ceiling of the power bus, and the calibrated bound $\hat{P}_{im}^{\text{CP}}$ makes the constraint checkable in advance.

\subsection{Problem Formulation}\label{SM_OBJ}
Our objective is to maximize the minimum long-term quality delivered per task arrival, which we call max-min quality.  Three families of decisions are optimized jointly, namely deployment $y_{sm}$, offloading $\alpha_{is}^t$, and scheduling $x_{ism}^t$.

Let $q_i^t=\sum_{s,m}x_{ism}^tQ_{im}$ denote the quality delivered to source $i$ in slot $t$.
Because $Q_{im}=0$ for every front stage, quality is credited only when a complete result becomes available.
Define $\bar q_i=\lim_{T\to\infty}T^{-1}\sum_{t=1}^{T}\mathbb{E}[q_i^t]$ and let $\lambda_i=\mathbb{E}[g_i^t]>0$ denote the arrival rate of source $i$.
The stochastic optimization problem is
\begin{align}
\max_{\boldsymbol{\pi},U} \quad & U \tag{$\mathbf{P}$} \label{P_stoch} \\[3pt]
\text{s.t.} \quad & \eqref{C9}\mbox{-}\eqref{C_pipe_isl},\; \eqref{C8}, \nonumber \\
& \bar q_i \geq \lambda_i U, \quad \forall i, \label{C_quality_floor}\\
& \lim_{T \to \infty} \frac{1}{T} \sum_{t=1}^{T} \mathbb{E}\!\left[\sum_{i,m} z_{ism}^t \frac{\mathbb{E}[E_{im}]}{N_{im}} - \omega_s^t\right] \leq 0, \; \forall s, \label{C_longE}
\end{align}
where $\boldsymbol{\pi} = [\alpha_{is}^t, y_{sm}, x_{ism}^t]$ collects all decision variables and $z_{ism}^t$ follows from $x$ via~\eqref{C6a}.  
Constraint~\eqref{C_longE} requires each satellite's long-term inference energy to remain within its harvested energy budget~\cite{neely2010stochastic}.
Constraint~\eqref{C_quality_floor} is the epigraph form of $\max_{\boldsymbol{\pi}}\min_i \bar q_i/\lambda_i$.  Normalization by $\lambda_i$ prevents a source with more arrivals from receiving an automatic advantage.
The deterministic platform load is handled by the battery dynamics and the eclipse-reserve guard, while~\eqref{C8} remains a hard per-slot power constraint.
The sums over $(i,m)$ in the long-term budget~\eqref{C_longE} and in the power cap~\eqref{C8} range over all executions, whether standalone or a stage of a split pipeline.  
A split task charges its front-stage energy and power to the satellite running the front stage and its rear-stage costs to the satellite running the rear stage.

Problem~\eqref{P_stoch} couples decisions across time through battery dynamics, non-preemptive execution, and pipeline precedence.
With complete future information, its finite-horizon form is a mixed-integer linear program (MILP).
The number of binary variables scales as $O(|\mathcal{I}|\,|\mathcal{S}|^2\,|\mathcal{M}|\,|\mathcal{T}|)$,
where the $|\mathcal{S}|^2$ factor counts the ordered pairs $(s, s')$ of a front-stage satellite and a rear-stage satellite that a split pipeline must choose.  
ORBIT avoids solving this full-horizon problem online.

\section{Robust Lyapunov Online Optimization}\label{SOLUTION}
%
ORBIT combines profiling-guided deployment with robust online scheduling.
Lyapunov optimization converts the long-term energy and quality constraints into virtual queues, yielding a per-slot scheduling objective that requires no future stochastic information~\cite{neely2010stochastic}.
An eclipse-reserve guard protects physical battery feasibility, while an orbit-level drift analysis characterizes recovery after zero-harvest intervals.

\subsection{Two-Timescale Decomposition}\label{SOL_DECOMP}
ORBIT separates decisions made before operation from decisions made in each slot.
Hardware profiling first defines the Pareto-efficient candidate set $\mathcal M$ and its measured costs.  The deployment $y_{sm}$ is then fixed before the horizon, while offloading $\alpha_{is}^t$ and scheduling $x_{ism}^t$ are selected online.

For a heterogeneous constellation, the fixed deployment can be obtained from a source-aware integer linear program (ILP).  Let $\eta_{im}$ indicate that source $i$ is assigned to an available standalone configuration or front stage $m\in\mathcal M_S\cup\mathcal M_F$.  Define $\widetilde Q_{im}=Q_{im}$ for $m\in\mathcal M_S$ and $\widetilde Q_{im}=Q_{i\varphi(m)}$ for $m\in\mathcal M_F$.
\begin{align}
\max_{\{y_{sm}\},\{\eta_{im}\},U^{\mathrm{dep}}} \quad
& U^{\mathrm{dep}}
\label{upper_ILP} \\[3pt]
\text{s.t.} \quad & \eqref{C9}, \; \eqref{C_deploy_pipe}, \nonumber\\
& \sum_{m\in\mathcal M_S\cup\mathcal M_F}\eta_{im}=1, \quad \forall i, \nonumber\\
& \eta_{im}\leq\sum_s y_{sm}, \quad \forall i,m\in\mathcal M_S\cup\mathcal M_F, \nonumber\\
& \eta_{im}\in\{0,1\}, \quad \forall i,m\in\mathcal M_S\cup\mathcal M_F, \nonumber\\
& U^{\mathrm{dep}}\leq\sum_{m\in\mathcal M_S\cup\mathcal M_F}
\eta_{im}\widetilde Q_{im}, \quad \forall i. \nonumber
\end{align}
%
The assignment constraints evaluate each source using one deployed configuration, while $U^{\mathrm{dep}}$ preserves the source-specific max-min objective.  Constraint~\eqref{C_deploy_pipe} ensures that every selected front stage has a deployed rear stage.
This optional ILP contains $|\mathcal{S}|\,|\mathcal{M}|+|\mathcal I|(|\mathcal M_S|+|\mathcal M_F|)$ binary variables and is solved once before operation.
It is a general placement formulation rather than an online component of ORBIT.  The evaluated homogeneous constellation instead uses a symmetric feasible deployment selected from the measured Pareto frontier.  In either case, the resulting deployment defines the configurations available to the online scheduler.


%
\subsection{Virtual Queues and Drift-Plus-Penalty}\label{SOL_VQ}
%
The online scheduler maintains an energy queue for each computing satellite and a quality-deficit queue for each source.

Let $e_s^t=\sum_{i,m}z_{ism}^t\mathbb{E}[E_{im}]/N_{im}$ denote the inference energy used by satellite $s$ in slot $t$.
The energy queue tracks its cumulative deficit:
\begin{eqnarray}\label{vq_energy}
Q_s^E(t\!+\!1)=\max\!\left\{Q_s^E(t)+e_s^t-\omega_s^t,\,0\right\}.
\end{eqnarray}
where $Q_s^E(0) = 0$.  The queue compares the inference energy spent with the energy harvested.  When inference outpaces the harvest, the backlog grows.  When solar energy is abundant, the backlog drains.  
The platform load $P_{\text{base}}$ is a deterministic drain and is not part of this queue.  It is handled by the per-slot feasibility constraints and by the eclipse-reserve guard~\eqref{guard}.  
Stabilizing $Q_s^E(t)$ in the mean-rate sense ensures the long-term energy budget constraint~\eqref{C_longE} is satisfied.

For each source $i \in \mathcal{I}$, the quality-deficit queue $Q_i^U(t)$ tracks the gap between a candidate max-min quality $U^{\text{tgt}}$ and the achieved quality.  The target is feasible when all such queues are mean-rate stable:
\begin{eqnarray}\label{vq_quality}
Q_i^U(t\!+\!1)
=
\max\!\left\{
Q_i^U(t)
+
g_i^t U^{\text{tgt}}
-
q_i^t,\;
0
\right\}\!,
\end{eqnarray}
%
The quality-deficit queue increases by
$U^{\text{tgt}}$ only when source $i$ generates a new task. When a task's final stage
(standalone or rear) starts in slot $t$, the delivered quality
$q_i^t>0$ is credited and offsets the accumulated deficit. 
Mean-rate stability of this
queue ensures that the long-term average delivered quality satisfies
$\bar q_i \geq \lambda_i U^{\text{tgt}}$.
Thus, the largest feasible target equals the optimum of~\eqref{P_stoch}.  At a fixed target, the drift penalty uses total quality as a secondary objective.

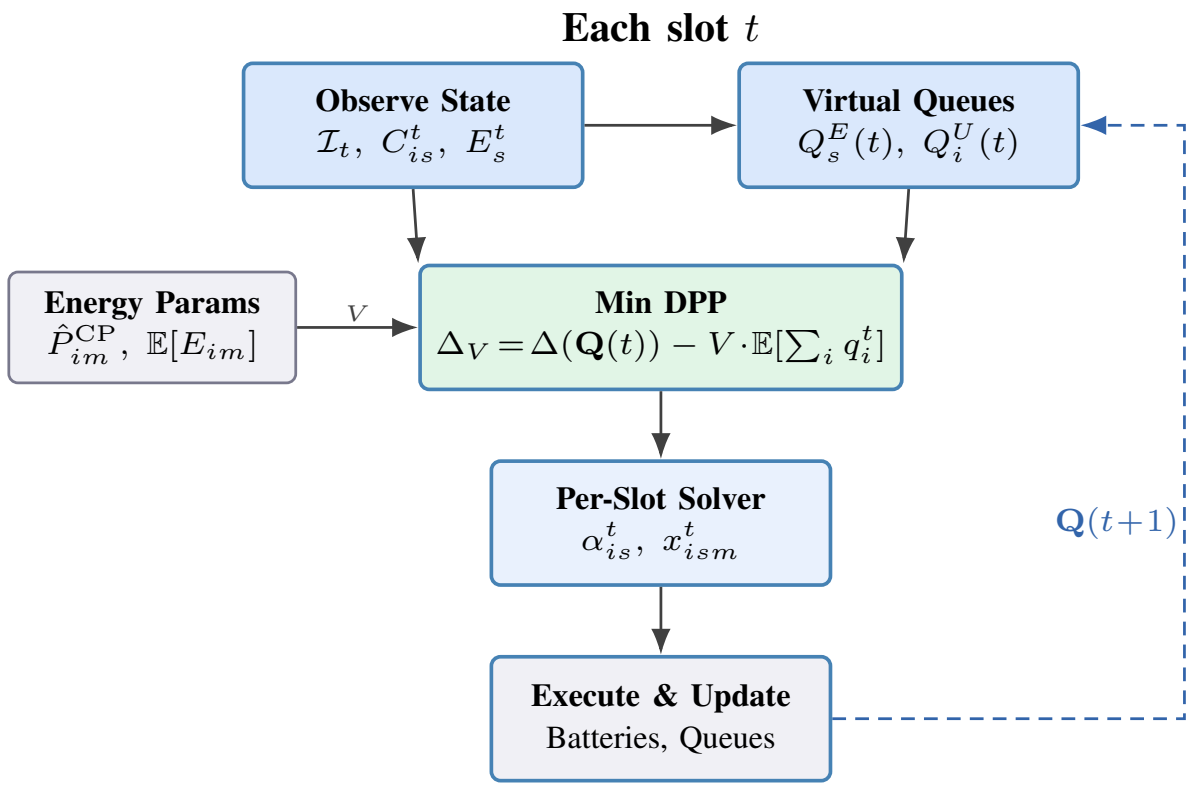
\begin{figure}[!t]
\centering
\definecolor{acblue}{RGB}{218,232,252}    
\definecolor{acbluedark}{RGB}{70,130,180}  
\definecolor{acgrey}{RGB}{240,240,245}     
\definecolor{acgreydark}{RGB}{120,120,140} 
\definecolor{acgreen}{RGB}{225,245,230}    
\definecolor{feedblue}{RGB}{50,100,170}    
\resizebox{0.88\columnwidth}{!}{%
\begin{tikzpicture}[
  block/.style={draw=acbluedark, rounded corners=2pt, thick,
    minimum width=26mm, minimum height=9.5mm, align=center,
    font=\scriptsize},
  sblock/.style={draw=acgreydark, rounded corners=2pt, semithick,
    minimum width=22mm, minimum height=8.5mm, align=center,
    font=\scriptsize},
  arr/.style={-Latex, semithick, color=black!75},
  fbarr/.style={-Latex, semithick, color=feedblue, densely dashed},
]

\node[font=\small\bfseries] (title) at (1.9, 0.75) {Each slot $t$};

\node[block, fill=acblue] (obs) at (0, 0)
  {\textbf{Observe State}\\[1pt] $\mathcal{I}_t,\; C_{is}^t,\; E_s^t$};
\node[block, fill=acblue] (vq) at (3.8, 0)
  {\textbf{Virtual Queues}\\[1pt] $Q_s^E(t),\; Q_i^U(t)$};

\node[sblock, fill=acgrey] (cape) at (-2.0, -1.55)
  {\textbf{Energy Params}\\[1pt] $\hat{P}_{im}^{\mathrm{CP}},\;\mathbb{E}[E_{im}]$};
\node[block, fill=acgreen] (dpp) at (1.9, -1.55)
  {\textbf{Min DPP}\\[1pt] $\Delta_V\!=\!\Delta(\mathbf{Q}(t)) - V\!\cdot\!\mathbb{E}[\sum_i q_i^t]$};

\node[block, fill=acblue!60] (solve) at (1.9, -3.05)
  {\textbf{Per-Slot Solver}\\[1pt] $\alpha_{is}^t,\; x_{ism}^t$};

\node[block, fill=acgrey] (exec) at (1.9, -4.55)
  {\textbf{Execute \& Update}\\[1pt] Batteries, Queues};

\draw[arr] (obs) -- (vq);
\draw[arr] (obs.south) -- (dpp.north west);
\draw[arr] (vq.south) -- (dpp.north east);
\draw[arr] (cape.east) -- (dpp.west) node[midway, above, font=\tiny, inner sep=1pt] {$V$};
\draw[arr] (dpp) -- (solve);
\draw[arr] (solve) -- (exec);

\coordinate (fbr) at ([xshift=8mm]vq.east);
\draw[fbarr] (exec.east) -| (fbr) -- (vq.east);
\node[font=\scriptsize, color=feedblue, left, inner sep=1pt] at (fbr|-solve) {$\mathbf{Q}(t\!+\!1)$};

\end{tikzpicture}%
}
\caption{The online scheduling loop of ORBIT. In each slot the system state and queue backlogs form the drift-plus-penalty (DPP) objective, and the executed decisions update the queues.}
\label{fig:lyapunov_framework}
\end{figure}

Define $\mathbf{Q}(t)=\{Q_s^E(t),Q_i^U(t)\}_{s\in\mathcal{S},i\in\mathcal{I}}$ and the quadratic Lyapunov function
\begin{eqnarray}\label{lyap_func}
L(\mathbf{Q}(t)) = \frac{1}{2}\sum_{s \in \mathcal{S}} (Q_s^E(t))^2
+ \frac{1}{2}\sum_{i \in \mathcal{I}} (Q_i^U(t))^2.
\end{eqnarray}
The one-slot conditional Lyapunov drift is:
\begin{eqnarray}\label{lyap_drift}
\Delta(\mathbf{Q}(t)) = \mathbb{E}\left[L(\mathbf{Q}(t+1)) - L(\mathbf{Q}(t)) \mid \mathbf{Q}(t)\right].
\end{eqnarray}
By the standard Lyapunov technique, $\Delta(\mathbf{Q}(t))$ can be upper-bounded as follows.  
Using the fact that $(\max\{a+b, 0\})^2 \leq a^2 + b^2 + 2ab$ for all $a, b$, we obtain
\begin{eqnarray}\label{drift_bound}
\Delta(\mathbf{Q}(t)) &\leq& B + \sum_{s} Q_s^E(t) \, \mathbb{E}\!\left[e_s^t - \omega_s^t \mid \mathbf{Q}(t)\right] \nonumber \\
&& + \sum_{i} Q_i^U(t) \, \mathbb{E}\!\left[g_i^t U^{\text{tgt}} - q_i^t \mid \mathbf{Q}(t)\right],
\end{eqnarray}
where $B$ is the finite constant
\begin{eqnarray}\label{B_constant}
B &=& \frac{1}{2}\sum_{s \in \mathcal{S}} \left[(e_s^{\max})^2 + (\omega_s^{\max})^2\right] \nonumber \\
&& +\; \frac{|\mathcal{I}|}{2}\left[(U^{\text{tgt}})^2 + (Q_{\max})^2\right],
\end{eqnarray}
where $e_s^{\max}=\max_{i,m}\mathbb{E}[E_{im}]/N_{im}$, $\omega_s^{\max}=E_s^{\max}$, and $Q_{\max}=\max_{i,m}Q_{im}$.
The bound follows by squaring the queue updates and bounding each single-slot increment.

The drift-plus-penalty function adds a penalty term weighted by the control parameter $V > 0$:
\begin{eqnarray}\label{dpp}
\Delta_V(\mathbf{Q}(t)) = \Delta(\mathbf{Q}(t)) - V \cdot \mathbb{E}\!\left[\sum_{i} q_i^t \;\middle|\; \mathbf{Q}(t)\right].
\end{eqnarray}
The penalty $\sum_i q_i^t$ is the total inference quality delivered in slot $t$.  
The quality virtual queues enforce the per-source floor associated with the max-min target.  Sources with large $Q_i^U(t)$ backlogs receive priority in the per-slot problem.  
The parameter $V$ controls the trade-off between queue stability and total delivered quality.  A larger $V$ gives more weight to total quality at the cost of larger queue backlogs.
Fig.~\ref{fig:lyapunov_framework} illustrates the resulting online scheduling loop.

\subsection{Per-Slot Scheduling Algorithm}\label{SOL_PERSLOT}
%
By the principle of opportunistic minimization~\cite{neely2010stochastic}, we minimize the right-hand side of the drift bound~\eqref{drift_bound} minus $V\sum_i \mathbb{E}[q_i^t]$ in each slot $t$.  
For standalone and front-stage decisions, the per-slot subproblem~\eqref{perslot} depends only on the current virtual queue backlogs $\mathbf{Q}(t)$ and the current system state.  
For a split task, starting its front stage at slot~$t$ commits the rear stage to a predictable future slot, since the ISL topology and satellite availability are computable from the orbital ephemeris and the current execution state.  This limited lookahead spans at most $\max_{i,m} N_{im}$ slots and requires no stochastic future information.

Given the model deployment $\{y_{sm}\}$ and the current virtual queue backlogs, 
the decisions of slot $t$ proceed in two steps.  
First, all \emph{mandatory} rear-stage tasks, those whose front stages completed in the preceding slot, are assigned to their designated rear-stage satellites.  
Second, the satellite capacity left after the mandatory rear-stage tasks is allocated by solving:
\begin{align}
\min_{\alpha_{is}^t, x_{ism}^t} \quad & \sum_{s} Q_s^E(t) \cdot e_s^t \nonumber \\
& - \sum_{i} \big(Q_i^U(t) + V\big) \cdot q_i^t \label{perslot} \\[3pt]
\text{s.t.} \quad & x_{ism}^t \leq y_{sm}, \quad \forall i,s,m, \nonumber \\
& \alpha_{is}^t \cdot D_i \leq C_{is}^t \cdot \tau, \quad \forall i,s, \nonumber \\
& \sum_{i,m} z_{ism}^t \leq 1, \quad \forall s, \nonumber \\
& x_{ism}^t \leq \alpha_{is}^t, \; \forall i,s,\, m \in \mathcal{M}_S \cup \mathcal{M}_F, \nonumber \\
& \eqref{C_pipe_prec}\mbox{-}\eqref{C_pipe_isl}, \nonumber \\
& P_{\text{base}} + \sum_{i,m} z_{ism}^t \hat{P}_{im}^{\text{CP}} \leq P_s^{\text{cap}}, \quad \forall s, \nonumber \\
& e_s^t \leq b_s^t + \omega_s^t, \quad \forall s. \nonumber
\end{align}
The objective~\eqref{perslot} is obtained by dropping the terms
$\sum_i Q_i^U(t) g_i^t U^{\text{tgt}}$, which are constant with
respect to the per-slot decision variables. 
Let $\mathcal{I}_t = \{i \in \mathcal{I} : g_i^t = 1\}$ denote the set
of sources that generate a new observation task in slot $t$. When
deciding to start a front stage on satellite $s_1$, the scheduler
verifies that an ISL-connected satellite $s_2$ with the corresponding
rear-stage deployment will be available in slot $t + N_{im}$. 
This verification uses deterministic orbital information and the current
execution state.

The instantaneous power cap~\eqref{C8} and battery feasibility remain hard per-slot constraints.
They prevent power-cap violations and battery depletion independently of the long-term virtual queues.

Algorithm~\ref{alg:lyapunov} summarizes the complete procedure.  Phase~1 fixes a feasible deployment before the horizon.  Phase~2 solves the per-slot problem~\eqref{perslot} and updates the virtual queues.

\begin{algorithm}[!t]
\DontPrintSemicolon
\caption{Robust Lyapunov Online Scheduling for Energy-Aware Collaborative VLM Inference}\label{alg:lyapunov}
\KwInput{Satellite set $\mathcal{S}$, VLM configurations $\mathcal{M}$, energy parameter lookup table, control parameter $V$, quality target $U^{\text{tgt}}$.}
\KwOutput{Per-slot scheduling decisions $\{\alpha_{is}^t, x_{ism}^t\}$.}
\vspace{2mm}
\textbf{Phase 1: Profiling and Fixed Deployment} \;
Remove dominated configurations and obtain a feasible $\{y_{sm}\}$, using~\eqref{upper_ILP} when placement optimization is required \;
\vspace{2mm}
\textbf{Phase 2: Online Per-Slot Scheduling} \;
Initialize $Q_s^E(0)=0$ for all $s$;
$Q_i^U(0) = 0$ for all $i$ \;
\For{$t = 1, 2, \ldots, T$}{
  Observe the current state: sources generating new tasks
  $\mathcal{I}_t$, channels $\{C_{is}^t\}$, ISL connectivity
  $\{\ell_{ss'}^t\}$, harvested energy $\{E_s^t\}$, and battery
  levels $\{b_s^t\}$ \;
  Schedule mandatory rear stages for pipelines whose front stages
  have completed \;
  Solve per-slot subproblem~\eqref{perslot} for remaining capacity to obtain $\{\alpha_{is}^{t*}, x_{ism}^{t*}\}$ \;
  Execute decisions: upload, schedule tasks, transfer activations \;
  Update virtual queues via~\eqref{vq_energy} and~\eqref{vq_quality} \;
  Update battery: $b_s^{t+1} = \min\!\big\{\max\!\{b_s^t + \omega_s^t - e_s^t - P_{\text{base}}\,\tau,\; 0\},\; B_s^{\max}\big\}$ \;
}
\end{algorithm}

The per-slot subproblem~\eqref{perslot} is compact, with the following variable counts.  
It has at most $|\mathcal{I}_t| \cdot |\mathcal{S}|$ binary variables for standalone tasks and $|\mathcal{I}_t| \cdot |\mathcal{S}|^2$ for pipeline pairs.  The pipeline terms are sparse because each satellite has four ISL neighbors.  The effective count is therefore $O(|\mathcal{I}_t| \cdot |\mathcal{S}|)$.
Once a front stage starts, the rear stage is fixed by~\eqref{C_pipe_couple}\mbox{-}\eqref{C_pipe_isl}, and the optimizer decides only whether to initiate new tasks.  A designated lead satellite collects queue states via ISL and broadcasts the decisions within one slot.

\subsection{Robust Extension for Eclipse Periods}\label{SOL_ROBUST}
During eclipse, the satellite's panels harvest nothing and $\omega_s^t = 0$.  The energy queue~\eqref{vq_energy} grows as long as tasks draw on the battery.
A conventional proof based on uniform negative drift does not directly cover a zero-harvest interval.
Following~\cite{Huang2025RobustLyapunov}, the analysis permits temporary positive drift during eclipse and requires recovery over the full orbital cycle.

Let $t_k$ denote the first slot of orbital cycle $k$.  Because the one-slot drift can be positive during eclipse, we analyze the accumulated drift and quality over each complete orbit.  Queue-independent cycle comparison rules provide energy and service margins over the full cycle.  The eclipse-reserve guard separately protects physical battery energy.

Physical battery survival is enforced separately by an eclipse-reserve guard.  Let $N_s^{\text{ecl}}(t)$ denote the number of eclipse slots remaining before satellite $s$ next enters sunlight, computable offline from the TLE data, and let $\rho \in (0,1]$ be a reserve fraction.  The scheduler accepts an action on satellite $s$ only if
\begin{eqnarray}\label{guard}
b_s^t + \omega_s^t - e_s^t - P_{\text{base}}\,\tau \geq \rho \, P_{\text{base}}\, \tau\, N_s^{\text{ecl}}(t),
\end{eqnarray}
and idles otherwise.  
The guard reserves energy for the platform load during eclipse.  For $\rho=1$, repeated application of~\eqref{guard} leaves enough battery energy for all remaining eclipse slots, provided no unmodeled load is introduced.  The cycle-recovery condition additionally requires the sunlit supply and admitted workload to drain the virtual backlog accumulated during eclipse.

\section{Theoretical Analysis}\label{ANALYSIS}
%
During eclipse, $\omega_s^t=0$ while $e_s^t\geq0$.  No policy can maintain a strictly negative energy increment in every slot.  We therefore establish the fixed-target guarantees of Algorithm~\ref{alg:lyapunov} over complete orbital cycles, the shortest intervals over which harvested energy can exhibit a surplus.

The finite-horizon benchmark assumes full future knowledge.  Its max-min objective is
\begin{align}
\max_{\boldsymbol{\pi}, U} \quad & U \tag{$\mathbf{P}_{\text{off}}$} \label{MILP_full} \\[3pt]
\text{s.t.} \quad & \eqref{C9}\mbox{-}\eqref{C_pipe_isl},\; \eqref{C8}, \nonumber \\
& U \sum_t g_i^t \leq \sum_{s,m,t} x_{ism}^t Q_{im}, \quad \forall i. \label{C1}
\end{align}
For a fixed realization,~\eqref{MILP_full} is a MILP because the observed arrival counts are constants.  It is used as an empirical full-information benchmark.  The theoretical comparison below is narrower: it fixes $U^{\mathrm{tgt}}$ and compares ORBIT with queue-independent rules that obey the same per-slot power, battery, pipeline, and reserve constraints.

\subsection{Cycle-Level Stability and Optimality}\label{AN_STABLE}
Let $C_k=\{t_k,\ldots,t_{k+1}-1\}$ denote orbital cycle $k$, where $t_{k+1}=t_k+N_{\mathrm{orb}}$ and $N_{\mathrm{orb}}=T_{\mathrm{orb}}/\tau$.  Define
\begin{align}
a_s^E(t)&=e_s^t-\omega_s^t,
&a_i^U(t)&=g_i^tU^{\mathrm{tgt}}-q_i^t,\nonumber\\
F_k^{\boldsymbol\pi}&=\sum_{t\in C_k}\sum_i q_i^t(\boldsymbol\pi),
&L_k&=L(\mathbf Q(t_k)), \nonumber\\
f_{\max}&=|\mathcal I|Q_{\max}. \label{cycle_terms}
\end{align}
The queue increments satisfy $|a_s^E(t)|\leq r_s^E$ and $|a_i^U(t)|\leq r_i^U$, where $r_s^E=\max\{e_s^{\max},\omega_s^{\max}\}$ and $r_i^U=\max\{U^{\mathrm{tgt}},Q_{\max}\}$.  Set
\begin{align}
\Gamma&=\sum_s(r_s^E)^2+\sum_i(r_i^U)^2,\nonumber\\
C_{\mathrm{cyc}}&=N_{\mathrm{orb}}(B+C)
+\frac{N_{\mathrm{orb}}(N_{\mathrm{orb}}-1)}{2}\Gamma, \label{Ccyc_explicit}
\end{align}
where $C\geq0$ is the additive error of the per-slot solver.  An exact solver has $C=0$.
For a comparison rule $\boldsymbol\pi$, write $A_{s,k}^{E,\boldsymbol\pi}=\sum_{t\in C_k}a_s^E(t)$ and $A_{i,k}^{U,\boldsymbol\pi}=\sum_{t\in C_k}a_i^U(t)$.

\begin{assumption}[Cycle feasibility]\label{ass:physical}
The ephemeris is $N_{\mathrm{orb}}$-periodic, and the distributions of arrivals and solar perturbations repeat across cycles independently of the virtual queues.  In every cycle, queue-independent comparison rules select actions from the same feasible sets as ORBIT, including its current pipeline commitments and reserve guard.  A strictly feasible rule $\boldsymbol\pi^\epsilon$ satisfies
\begin{align}
\mathbb E[A_{s,k}^{E,\boldsymbol\pi^\epsilon}\mid\mathbf Q(t_k)]&\leq-\epsilon_s^E, \label{cond:energy}\\
\mathbb E[A_{i,k}^{U,\boldsymbol\pi^\epsilon}\mid\mathbf Q(t_k)]&\leq-\epsilon_i^U, \label{cond:quality}
\end{align}
where all margins are positive.  An optimal zero-deficit rule $\boldsymbol\pi^*$ satisfies the same inequalities with zero right-hand sides and achieves expected per-slot total quality $q_{\Sigma,\mathrm{cyc}}^*=N_{\mathrm{orb}}^{-1}\mathbb E[F_k^{\boldsymbol\pi^*}]$.
\end{assumption}

Define the long-term per-slot total quality achieved by Algorithm~\ref{alg:lyapunov} as
\begin{equation}
\bar q_\Sigma^{\mathrm{ALG}}
=\liminf_{T\to\infty}\frac{1}{T}
\sum_{t=0}^{T-1}\mathbb E\!\left[\sum_i q_i^t\right].
\label{alg_total_quality}
\end{equation}

\begin{theorem}[Cycle-Level Fixed-Target Performance]\label{thm_stable}
Under Assumption~\ref{ass:physical}, let $\epsilon=\min\{\min_s\epsilon_s^E,\min_i\epsilon_i^U\}$.  Algorithm~\ref{alg:lyapunov} satisfies
\begin{align}
\limsup_{K\to\infty}\frac1K\sum_{k=0}^{K-1}
\mathbb E[\|\mathbf Q(t_k)\|_1]
&\leq\frac{C_{\mathrm{cyc}}+VN_{\mathrm{orb}}f_{\max}}{\epsilon}, \label{queue_bound}\\
\bar q_\Sigma^{\mathrm{ALG}}
&\geq q_{\Sigma,\mathrm{cyc}}^*
-\frac{C_{\mathrm{cyc}}}{VN_{\mathrm{orb}}}. \label{opt_gap}
\end{align}
The virtual queues are mean-rate stable over all slots.  Hence~\eqref{C_longE} holds and $\bar q_i^{\mathrm{ALG}}\geq\lambda_iU^{\mathrm{tgt}}$ for every source.
\end{theorem}
\begin{proof}
For any comparison rule $\boldsymbol\pi$, summing the one-slot drift-plus-penalty bounds over $C_k$ gives
\begin{align}
&\mathbb E[L_{k+1}-L_k-VF_k^{\mathrm{ALG}}\mid\mathbf Q(t_k)]\nonumber\\
&\quad\leq C_{\mathrm{cyc}}
+\sum_sQ_s^E(t_k)\mathbb E[A_{s,k}^{E,\boldsymbol\pi}\mid\mathbf Q(t_k)]\nonumber\\
&\qquad+\sum_iQ_i^U(t_k)\mathbb E[A_{i,k}^{U,\boldsymbol\pi}\mid\mathbf Q(t_k)]
-V\mathbb E[F_k^{\boldsymbol\pi}\mid\mathbf Q(t_k)]. \label{cycle_dpp_bound}
\end{align}
Indeed, $|Q_j(t)-Q_j(t_k)|\leq(t-t_k)r_j^{\max}$ for every queue $j$.  The accumulated replacement error is at most $N_{\mathrm{orb}}(N_{\mathrm{orb}}-1)\Gamma/2$, which yields~\eqref{Ccyc_explicit}.

Substituting $\boldsymbol\pi^\epsilon$ into~\eqref{cycle_dpp_bound}, using $0\leq F_k^{\mathrm{ALG}}\leq N_{\mathrm{orb}}f_{\max}$, and summing over cycles proves~\eqref{queue_bound}.  Bounded increments extend strong stability at orbital boundaries to mean-rate stability over all slots.  Telescoping the virtual-queue updates gives the stated constraints.

Substituting $\boldsymbol\pi^*$ into~\eqref{cycle_dpp_bound} removes the queue-weighted terms.  Summing over $K$ cycles, using $L(\mathbf Q(t_K))\geq0$, dividing by $VN_{\mathrm{orb}}K$, and taking $K\to\infty$ proves~\eqref{opt_gap}.
\end{proof}

The gap in~\eqref{opt_gap} concerns total quality at a fixed cycle-feasible max-min target.  Since $N_{\mathrm{orb}}$ is fixed, it is $O(1/V)$, while~\eqref{queue_bound} is $O(V)$.  The explicit constant is a conservative worst-case bound that scales quadratically with the cycle length; it establishes the order rather than predicting the measured gap.  From~\eqref{C_quality_floor},
\begin{eqnarray}\label{target_boundary}
U^*=\sup\{U: \bar q_i\geq\lambda_iU,\ \forall i,\ \text{is cycle-feasible}\}.
\end{eqnarray}
Its monotonicity permits an outer bisection without changing the per-slot scheduler.

\subsection{Robustness to Cycle Perturbations}\label{AN_ROBUST}
Let $\bar d\in[0,1)$ bound the fractional reduction of every nominal margin in~\eqref{cond:energy} and~\eqref{cond:quality}.  Physical battery survival additionally requires
\begin{align}
P_s^{\mathrm{solar}}T_{\mathrm{sun}}
&>P_{\mathrm{base}}T_{\mathrm{orb}}+\overline E_{s,\mathrm{orb}}^{\mathrm{inf}}, \label{cond:platform2}\\
B_s^{\max}
&\geq P_{\mathrm{base}}T_{\mathrm{ecl}}+\overline E_{s,\mathrm{ecl}}^{\mathrm{adm}}, \label{cond:ecl}
\end{align}
where $\overline E_{s,\mathrm{orb}}^{\mathrm{inf}}$ bounds inference energy per orbit under the strictly feasible rule and $\overline E_{s,\mathrm{ecl}}^{\mathrm{adm}}$ bounds admitted inference energy during eclipse.
At eclipse entry, the stored energy $b_s^{t_{\mathrm{ecl}}}$ must also be at least the right-hand side of~\eqref{cond:ecl}.

\begin{theorem}[Disturbance-Aware Cycle Stability]\label{thm:phys}
If the perturbed cycle retains margins $(1-\bar d)\epsilon_s^E$ and $(1-\bar d)\epsilon_i^U$, then
\begin{align}\label{drift:phys}
\mathbb E[L_{k+1}-L_k\mid\mathbf Q(t_k)]
&\leq C_{\mathrm{cyc}}+VN_{\mathrm{orb}}f_{\max}\nonumber\\
&\quad-(1-\bar d)\epsilon\|\mathbf Q(t_k)\|_1.
\end{align}
Consequently,
\begin{equation}\label{cycle_average}
\limsup_{K\to\infty}\frac1K\sum_{k=0}^{K-1}
\mathbb E[\|\mathbf Q(t_k)\|_1]
\leq\frac{C_{\mathrm{cyc}}+VN_{\mathrm{orb}}f_{\max}}
{(1-\bar d)\epsilon}.
\end{equation}
If a zero-deficit comparison rule remains feasible under the perturbed cycle law, the quality bound~\eqref{opt_gap} holds relative to its optimum.  If $\rho=1$ and the entry-energy condition above holds, the reserve guard also preserves enough energy for the platform throughout eclipse.
\end{theorem}
\begin{proof}
Replacing each nominal margin in the stability part of Theorem~\ref{thm_stable} by its retained value proves~\eqref{drift:phys}.  Summation over cycles gives~\eqref{cycle_average}.  The optimality argument uses a zero-deficit comparison rule and is unchanged.  For $\rho=1$,~\eqref{guard} leaves at least $P_{\mathrm{base}}\tau N_s^{\mathrm{ecl}}(t)$ after every admitted action.  Induction over the remaining eclipse slots proves platform survival.
\end{proof}


\section{Performance Evaluation}\label{EVAL}
The evaluation examines whether ORBIT remains stable on real orbital traces, what this stability contributes to deployability, and what performance it costs.
We present the setup and benchmarks before evaluating stability, robustness, fairness, and lookahead.

\subsection{Experimental Setup}\label{EV_SETUP}
\begin{figure}[!t]
\centering
\includegraphics[width=\columnwidth]{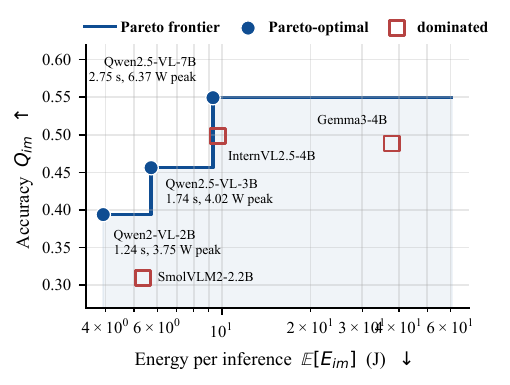}
\caption{Measured accuracy and energy of the six VLMs.  The Qwen 2B, 3B, and 7B models form the Pareto frontier.}
\label{fig:tradeoff}
\end{figure}

We ground the simulator in hardware measurements.
%
We profile six VLMs from 2B to 7B on 1300 NWPU-RESISC45 (RESISC45) images, with 19 to 41 images per category~\cite{Cheng2017RESISC45}.  Each model uses 4-bit quantization on an NVIDIA Jetson Orin NX in 15\,W mode.
Latency is timed per image, power is sampled at 50\,ms intervals with
\texttt{tegrastats}, and energy integrates power over the inference window.
%
Figure~\ref{fig:tradeoff} shows the measured accuracy-energy landscape and annotates the deployed tiers with latency and peak power.

The Qwen 2B, 3B, and 7B models form the Pareto frontier and share a compatible split interface.
The 7B tier exceeds the memory available for standalone execution and is deployed as a split pipeline.
The frontier defines $\mathcal M$.  The evaluation fixes a symmetric deployment of both standalone tiers and both 7B stages on every computing satellite.  This isolates the online scheduler; the optional heterogeneous placement ILP in~\eqref{upper_ILP} is not evaluated.

The peak bound $\hat{P}_{im}^{\text{CP}}$ is the maximum per-inference peak observed over the benchmark.  
The 7B tier reaches a 6.37\,W peak against a 3.77\,W median, which makes the peak-power check active under the 15\,W system cap.

%
We measure $h$ by running the two 7B stages as separate processes connected through a remote procedure call over an ISL-shaped link.
The split output matches the monolithic model exactly on all twenty test cases.  
The measured handoff is dominated by protocol delay at laser-class rates.
It ranges from $0.25$ to $0.69$\,s under intra-plane delays, and we use $h=0.69$\,s.
The simulation parameters are summarized in Table~\ref{tab_simparam}.  The panel and battery follow fixed sizing rules applied to the orbital trace.
At the considered laser-ISL rates, all raw-image uploads can be completed within one slot.  Hence, the upload constraint~\eqref{C3b} never binds.  
All policies evaluate the same set of feasible actions, which include the split option, the ISL handoff check, the per-slot energy check, and the peak-power check; they differ only in how they select among these actions, with quality ties broken uniformly at random.  
The simulation commits one centralized decision per slot, and every reported value is averaged over 10 random seeds.  We use a 5\% downtime service-level agreement (SLA) to determine deployment feasibility.

\begin{table}[!t]
\centering\footnotesize
\caption{\label{tab_simparam}Simulation parameters of the TLE mainline.}
\begin{tabular}{@{}ll@{}}
\toprule
Slot length $\tau$; horizon & 1\,s; three orbits \\
Computing satellites; sources & 4; 6 \\
Arrival probability $\lambda_i$ & 0.10 per slot \\
Platform baseline $P_{\text{base}}$ & 7\,W \\
Power cap $P^{\text{cap}}$ & 15\,W \\
Panel $P^{\text{solar}}$ & 12.2\,W ($1.114\times$ sustainability floor) \\
Battery $B^{\max}$ & 16.6\,kJ ($1.151\times$ eclipse need) \\
Solar perturbation & 6.7\% relative std \\
Reserve fraction $\rho$ & 0.30 \\
Handoff $h$ & 0.69\,s \\
Quality target $U^{\text{tgt}}$ & 0.30 \\
Lyapunov weight $V$ & 1 unless swept \\
Seeds per point & 10 \\
Availability SLA & 5\% downtime \\
\bottomrule
\end{tabular}
\end{table}

%
Across the evaluation, each experiment reports the metrics relevant to its question.  All six appear in the headline comparison in Table~\ref{tab_split}.  The stability studies track the virtual-queue backlogs in Figs.~\ref{fig:stab20} and~\ref{fig:cycle}, while the lookahead study includes the online decision time in Fig.~\ref{fig:lookahead}.
(I) \textbf{Max-min quality} is the objective of problem~\eqref{P_stoch}, where, for each source, we normalize its total delivered quality by its expected number of task arrivals and take the minimum value across all sources.
(II) \textbf{Downtime} is the fraction of computing-satellite slots spent in protective recovery.  This controlled load-shedding state protects the battery and differs from an irreversible hardware failure.  A policy that exceeds the 5\% SLA is infeasible for deployment.
(III) \textbf{Service rate} is the ratio of the number of tasks started for inference to the total number of task arrivals.
(IV) \textbf{Split count} is the total number of tasks served through split inference.
(V) \textbf{Total delivered quality} is the accumulated inference quality over all served tasks.
(VI) \textbf{Mean quality} is the total delivered quality normalized by the expected number of arrivals across all sources.

\subsection{Scenarios and Datasets}\label{EV_SCEN}
The mainline uses Simplified General Perturbations 4 (SGP4) propagation of a public Starlink TLE snapshot on a 550\,km shell.
It contains four adjacent satellites from one orbital plane and runs at 1\,s resolution for three orbits.
The trace has an approximately 95\,min period, a 0.639 sunlit fraction, approximately 1800\,km neighbor ranges, and continuous neighbor connectivity.
Adjacent satellites enter eclipse nearly together.

We also use a controlled cross-plane contrast with staggered eclipse phases and intermittent cross-plane links.
Its sunlit fraction is 0.60, with a 13\,W panel and an 18\,kJ battery under the same sizing rules.

Each sensing source represents one RESISC45 land-cover class, and $Q_{im}$ is the measured per-class accuracy.
The six mainline classes span different model preferences.
For example, mountain scores 0.19, 0.33, and 0.78 with the 2B, 3B, and 7B tiers, while church reaches 0.49 with both 3B and 7B.
This heterogeneity requires the scheduler to select models from measured source-specific quality rather than model size alone.
The simulator holds these calibrated $Q_{im}$ values fixed and evaluates scheduling under heterogeneous model quality and resource costs.

\subsection{Benchmark Methods}\label{EV_BENCH}
We compare against four baselines, as follows.
(I) \textbf{QMax} takes the highest-quality feasible action, reaching for the 7B split whenever two satellites are free.
(II) \textbf{EMin} takes the cheapest feasible action.
(III) \textbf{RFit} selects uniformly at random among the actions that pass the feasibility checks.  Random selection therefore occurs only after the same energy, peak, and ISL screening applied by every policy.
(IV) \textbf{Static} runs a fixed 3B standalone configuration on the highest-battery satellite.

Feasibility screening uses constant-time comparisons with measured parameters and ephemeris lookups.
Including this screening, ORBIT takes $27\,\mu$s per decision against the 1\,s slot.

The lookahead comparison varies the planning window $W$ while holding all other settings fixed.
ORBIT uses the current state, denoted by $W=0$.
Model predictive control (MPC) solves a windowed MILP over 30\,s macro-slots using deterministic orbital schedules and expected future arrivals.
It replans every 60\,s with the COIN-OR Branch-and-Cut (CBC) solver at a 0.5\% relative optimality gap.  The windows are 1035, 2070, and 5736\,s, corresponding approximately to half an eclipse, one eclipse, and one orbit.
Every executed MPC action passes the same feasibility checks as the other policies.
The offline MILP uses complete future information, denoted by $W=\infty$, and provides the noncausal upper bound.


\subsection{Performance Results}\label{EV_RES}
The results follow the three evaluation objectives.  The first two studies test queue stability and cycle-level recovery.  We then examine deployability near the energy and connectivity boundaries.  The final studies quantify the fairness-throughput trade-off and the computational cost of lookahead.

\subsubsection{Stability and Target Feasibility}\label{EV_STAB}
\begin{figure}[!t]
\centering
\includegraphics[width=\columnwidth]{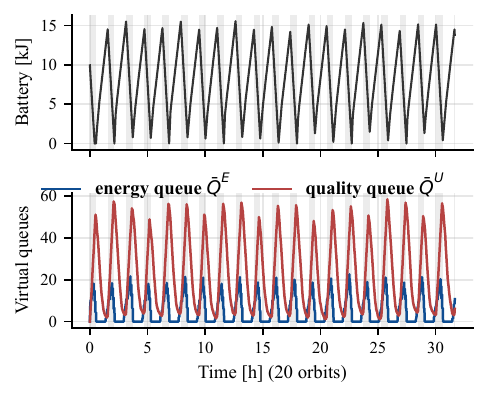}
\caption{Battery and virtual queues over twenty orbits.  Shaded bands indicate eclipse.}
\label{fig:stab20}
\end{figure}

A twenty-orbit run on the real trace is shown in Fig.~\ref{fig:stab20}.
The battery converges to a periodic cycle, while $Q^E(T)/T$ and $Q^U(T)/T$ decrease to $9.4\times10^{-5}$ and $5.4\times10^{-5}$.
Protective recovery occupies 0.60\% of satellite slots.
The queues remain sublinear despite their temporary growth during simultaneous eclipse, consistent with Theorem~\ref{thm:phys}.

\begin{figure}[!t]
\centering
\includegraphics[width=\columnwidth]{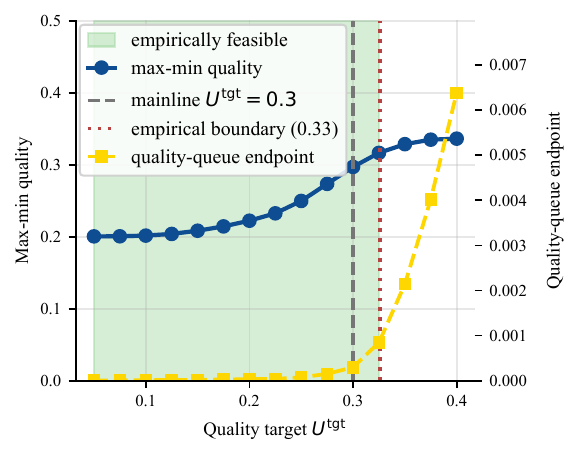}
\caption{Max-min quality and the normalized quality-queue endpoint against the target $U^{\text{tgt}}$.  The shaded region is the empirically feasible interval, and the dashed line marks the mainline target $U^{\text{tgt}}=0.30$.}
\label{fig:utgt}
\end{figure}

We next map the feasible region of the max-min target.  Fixing $V=30$ and the nominal energy parameters, we sweep $U^{\text{tgt}}$ from $0.05$ to $0.40$ in steps of $0.025$, running each target for twenty orbits under ten paired arrival seeds.  We mark a target feasible only if every source satisfies $\bar q_i/\lambda_i \geq U^{\text{tgt}} - \delta_{\mathrm{tol}}$ for a small tolerance $\delta_{\mathrm{tol}}$, both normalized queue endpoints stay below a declared tolerance, and downtime stays under the 5\% SLA.  The resulting max-min quality and normalized quality-queue endpoint are plotted in Fig.~\ref{fig:utgt}.  Its shaded interval identifies the empirically feasible region, which is monotone up to sampling noise as~\eqref{target_boundary} predicts.  With $\delta_{\mathrm{tol}}=0.01$, outer bisection locates the boundary at $0.326$ using $6$ target evaluations.  The dense sweep requires $15$, as summarized in Table~\ref{tab:utgt}.  The mainline target $U^{\text{tgt}}=0.30$ lies $8\%$ below this boundary and provides a feasible operating point with margin.

\begin{table}[!t]
\centering\footnotesize
\caption{\label{tab:utgt}Feasibility boundary of the max-min target.}
\begin{tabular}{@{}lcc@{}}
\toprule
Method & Boundary $U^{\text{tgt}}$ & Target evaluations \\
\midrule
Dense sweep ($\Delta U = 0.025$) & $0.325$ & $15$ \\
Outer bisection ($\delta_{\mathrm{tol}} = 0.01$) & $0.326$ & $6$ \\
\bottomrule
\end{tabular}
\end{table}

\begin{figure}[!t]
\centering
\includegraphics[width=\columnwidth]{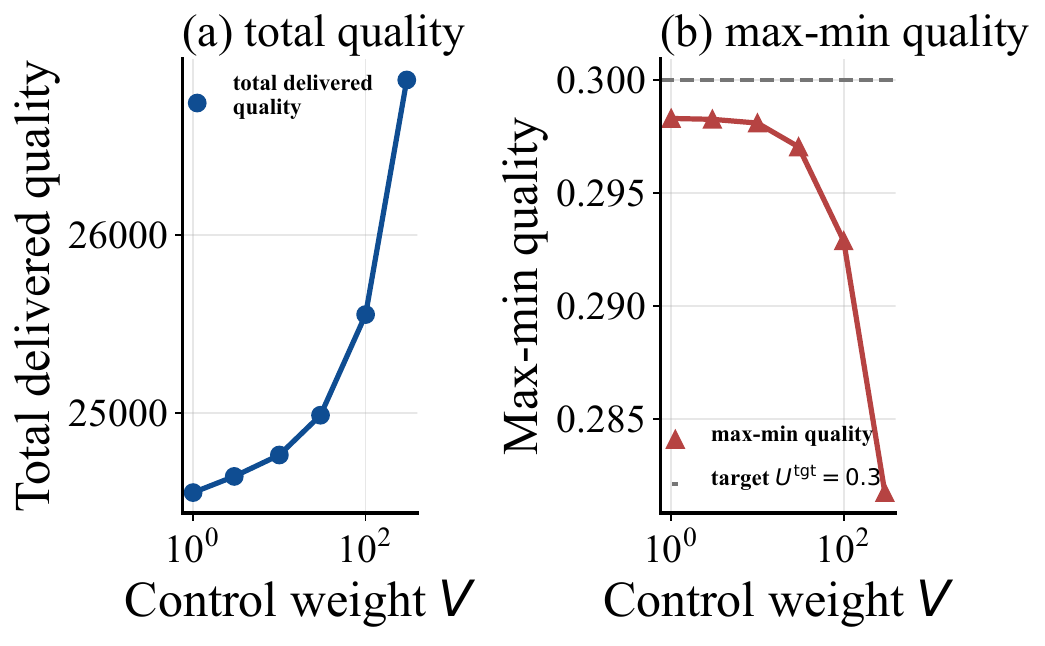}
\caption{Total delivered quality and max-min quality versus the control weight $V$ (log scale) at the mainline target $U^{\text{tgt}}=0.30$.}
\label{fig:vswap}
\end{figure}

\begin{figure}[!t]
\centering
\includegraphics[width=\columnwidth]{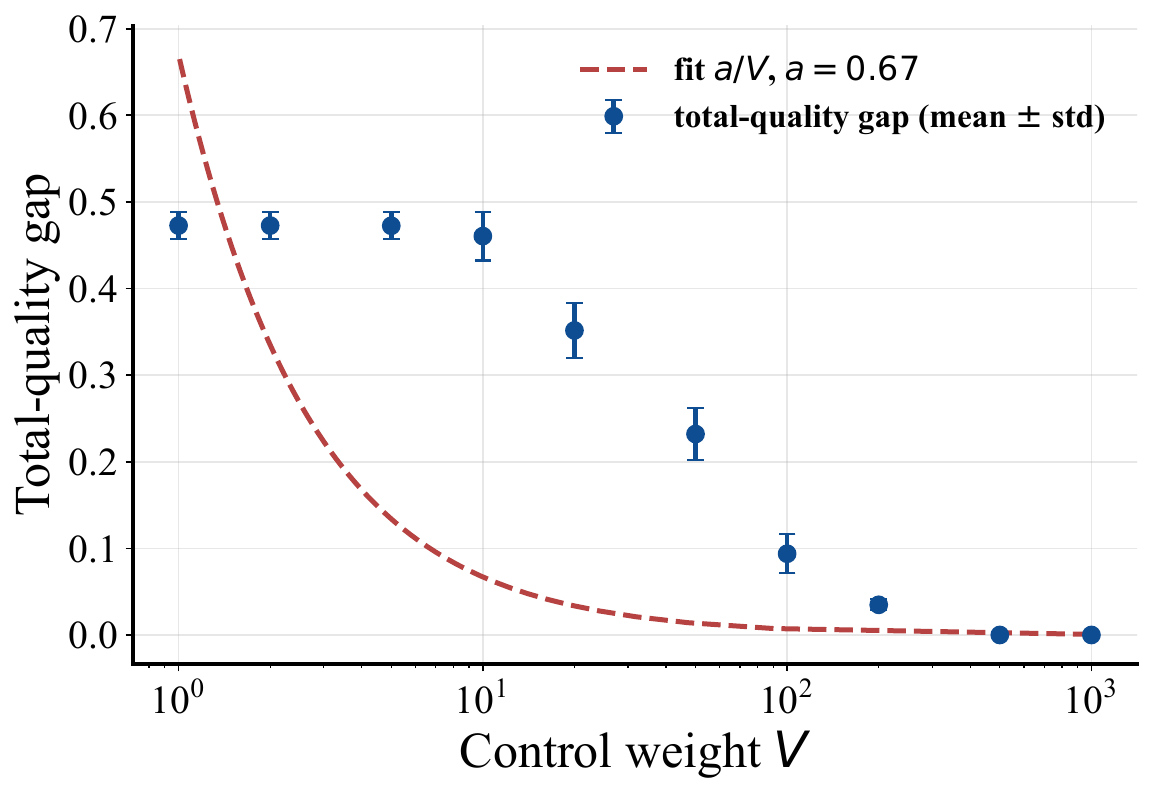}
\caption{Relative total-quality gap to the fixed-target offline benchmark versus $1/V$, with the fitted $O(1/V)$ line.}
\label{fig:gap}
\end{figure}

At the mainline target $U^{\text{tgt}}=0.30$, $8\%$ below the boundary in Fig.~\ref{fig:utgt}, we sweep $V$ over $\{1, 3, 10, 30, 100, 300\}$ on the same horizon and seeds.  The target remains satisfied for $V \leq 100$, as shown in Fig.~\ref{fig:vswap}.  Total delivered quality grows by $9\%$, from $24554$ to $26869$, while the average quality-queue backlog rises from $23$ to $75$.  Beyond $V=100$, the drift penalty favors total quality over per-source fairness, and the max-min quality falls below the tolerance.  We also solve twelve small instances with two satellites, two sources, and 48 slots to certified MILP optimality.  The total-quality gap to the fixed-target benchmark decreases with $1/V$, as illustrated in Fig.~\ref{fig:gap}.  The offline MILP upper-bounds $q_{\Sigma,\mathrm{cyc}}^*$, making the measured gap stricter than, rather than identical to, the comparator gap in~\eqref{opt_gap}.  A fit through the origin gives $0.670/V$ with a $95\%$ confidence interval of $[0.27, 1.07]$.  The gap reaches zero at $V\geq500$ because the finite integer instances attain the same discrete solution as the benchmark.  This saturation supports the direction of the theoretical trade-off rather than estimating its worst-case constant.

\begin{figure*}[!t]
\centering
\includegraphics[width=\textwidth]{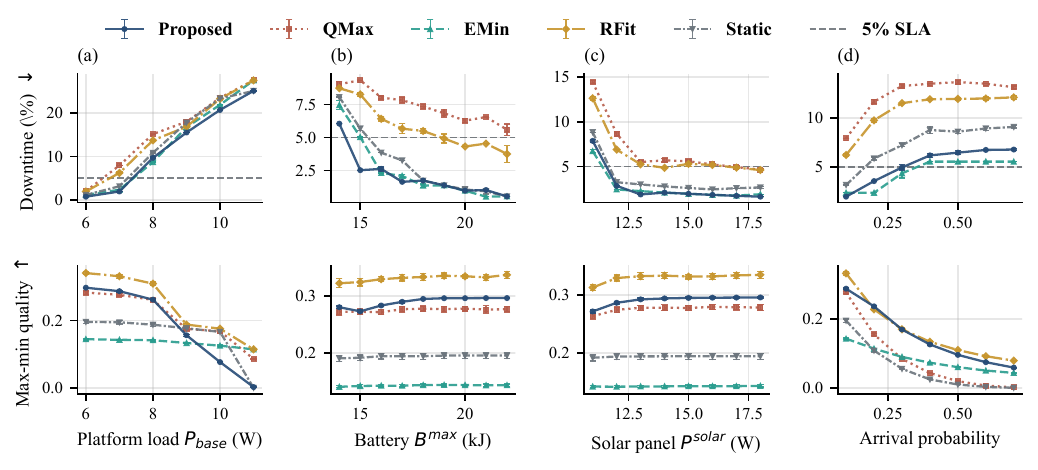}
\caption{Downtime and max-min quality under one-at-a-time parameter sweeps.  The dashed line marks the 5\% SLA.}
\label{fig:sens}
\end{figure*}

\subsubsection{Cycle-Level Recovery Under Eclipse}\label{EV_CYCLE}
Theorem~\ref{thm:phys} predicts negative drift outside a compact set when the cycle-level surplus loss remains below the nominal margin.  We examine the cycle margins and then measure empirical recovery speed.  The parameters used to check~\eqref{cond:platform2} and~\eqref{cond:ecl} are summarized in Table~\ref{tab_simparam}.  At the nominal configuration, $T_{\text{sun}}=3642$\,s and $P_s^{\text{solar}}=12.2$\,W provide approximately $44.4$\,kJ per orbit.  The platform consumes approximately $39.9$\,kJ because $T_{\text{orb}}=5700$\,s and $P_{\text{base}}=7$\,W.  The panel capacity is therefore $1.114\times$ the platform requirement.  The $2058$\,s eclipse requires approximately $14.4$\,kJ for the platform, while the battery stores $16.6$\,kJ.  This capacity is $1.151\times$ the eclipse requirement, and the eclipse-reserve guard limits inference energy during eclipse.  The quality condition~\eqref{cond:quality} holds when $U^{\text{tgt}}$ lies strictly inside the feasible region.  The operating point $U^{\text{tgt}}=0.30$ is $8\%$ below the empirical boundary in Fig.~\ref{fig:utgt}.

\begin{figure*}[!t]
\centering
\includegraphics[width=\textwidth]{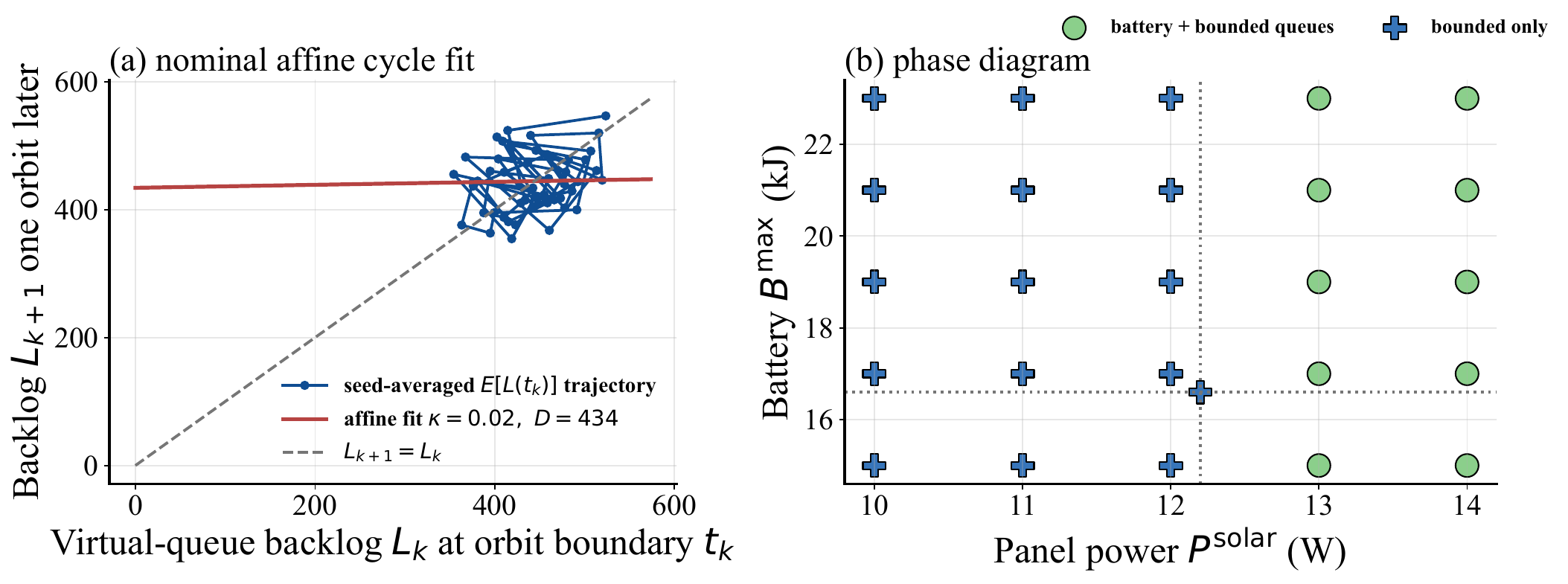}
\caption{Cycle-level recovery under eclipse: (a) the nominal affine fit of the Lyapunov backlog and (b) battery survival versus empirical queue recovery at $\rho=0.3$.}
\label{fig:cycle}
\end{figure*}

Second, as an empirical diagnostic of recovery speed we fit the affine cycle relation
\begin{eqnarray}\label{affine_env}
\mathbb{E}\!\left[L(\mathbf{Q}(t_{k+1}))\right] \approx \kappa\,\mathbb{E}\!\left[L(\mathbf{Q}(t_k))\right] + D.
\end{eqnarray}
After a five-cycle warm-up, we record $L(\mathbf{Q}(t_k))$ over fifty orbital cycles.  We sweep panel power over $[10,11,12,13,14]$\,W, battery energy over $[15,17,19,21,23]$\,kJ, and the reserve fraction over $[0.3,0.4,0.5]$.  We fit~\eqref{affine_env} and evaluate it on held-out cycles.  A setting is classified as empirically cycle-recovering when the fitted coefficient satisfies $0\leq\kappa<1$.  The orbit-boundary scatter and the phase diagram appear in Fig.~\ref{fig:cycle}, while Table~\ref{tab:cycle} summarizes this diagnostic and the physical outcomes.

The results distinguish queue recovery from battery survival.  The eclipse-reserve guard produces zero downtime in $30$ of the $76$ settings.  The fitted orbit-boundary relation classifies $58$ settings as cycle-recovering, and both properties hold in $30$.  At $\rho=0.3$, every tested setting satisfies the empirical recovery criterion, while battery survival requires sufficient panel power and capacity.  For the nominal setting, the fit gives $\kappa=0.02$ and $D=434$, with $L$ ranging from $354$ to $546$.  The fitted relation covers $60\%$ of the held-out cycles and is therefore treated as a recovery-speed diagnostic rather than a deterministic envelope.  Downtime is $0.39\%$.

\begin{table}[!t]
\centering\scriptsize
\setlength{\tabcolsep}{3pt}
\caption{\label{tab:cycle}Empirical cycle-recovery diagnostics and physical outcomes.  Coverage is the held-out-cycle fraction below the affine fit.}
\begin{tabular}{@{}lllccccc@{}}
\toprule
\multicolumn{3}{c}{Setting} & \multicolumn{5}{c}{Fitted / outcome} \\
$P^{\mathrm{sol}}$ & $B^{\max}$ & $\rho$ & $\kappa$ & $D$ & Cov. & Down. & Min.\ $b$ \\
\midrule
$12.2$ & $16.6$ & $0.30$ & $0.02$ & $434$ & $0.60$ & $0.39\%$ & $10.6$ \\
$10.0$ & $17.0$ & $0.30$ & $0.95$ & $3.1{\times}10^{3}$ & $0.35$ & $16.9\%$ & $3.5$ \\
$12.0$ & $15.0$ & $0.30$ & $0.86$ & $751$ & $0.45$ & $1.10\%$ & $9.0$ \\
$12.0$ & $17.0$ & $0.30$ & $0.01$ & $391$ & $0.50$ & $1.03\%$ & $11.0$ \\
\bottomrule
\end{tabular}
\end{table}

\subsubsection{Deployability and Fairness}\label{EV_MULTI}
The four-satellite mainline results are summarized in Table~\ref{tab_split}.
ORBIT runs approximately 1320 split tasks with 2.0\% downtime.
QMax and RFit execute more splits but exceed the 5\% SLA with 8.0\% and 6.2\% downtime.
EMin and Static remain deployable by avoiding the 7B pipeline.
ORBIT reaches the highest max-min quality among deployable policies, 0.288 against Static's 0.194 and EMin's 0.142, while staying within the SLA and sustaining the 7B pipeline.
This conclusion is not tied to a single threshold.  From the measured downtime values, ORBIT has the highest max-min quality among admissible policies for any SLA from 2.0\% up to, but not including, 6.2\%.  At 6.2\%, RFit becomes admissible and offers a higher-quality, lower-availability operating point.

RFit's max-min quality of 0.331 accompanies a service rate of 0.754 and 2664 split tasks, compared with 0.485 and approximately 1320 for ORBIT.  Its higher quality therefore comes from more aggressive feasible service and split execution, with the associated energy use increasing downtime.

The preferred policy also depends on the energy regime.  ORBIT first meets the SLA at 15\,kJ, one kilojoule before EMin and Static and four kilojoules before RFit.  RFit leads max-min quality after becoming deployable at 19\,kJ.
The reserve guard and $V$ act in sequence.  The guard first removes actions that threaten eclipse survival, and $V$ then selects among the remaining actions.  Under simultaneous eclipse, the guard is often binding and limits max-min quality to 0.259--0.288 across the three ORBIT settings.  Under staggered eclipse, phase diversity creates more feasible service windows and exposes a wider fairness-throughput range as $V$ changes.

\begin{table}[!t]
\centering\footnotesize
\setlength{\tabcolsep}{3pt}
\caption{\label{tab_split}Four-satellite comparison on the TLE mainline.  Downtime above 5\% violates the availability SLA.}
\begin{tabular}{lcccccc}
\toprule
Policy & \makecell{Peak\\viol.} & \makecell{Down\\time} & \makecell{Serv.\\rate} & \makecell{7B\\splits} & \makecell{Max-min\\qual.} & \makecell{Total\\qual.} \\
\midrule
Proposed ($V{=}1$)   & 0 & 2.0\% & 0.485 & $1320$ & $0.288$ & $3582$ \\
Proposed ($V{=}10$)  & 0 & 2.0\% & 0.487 & $1303$ & $0.287$ & $3617$ \\
Proposed ($V{=}100$) & 0 & 2.0\% & 0.501 & $1193$ & $0.259$ & $3809$ \\
\midrule
QMax & 0 & \textbf{8.0\%} & 0.726 & 3493 & 0.276 & 5883 \\
EMin & 0 & 2.4\% & 0.776 & 0 & 0.142 & 3199 \\
RFit & 0 & \textbf{6.2\%} & 0.754 & 2664 & 0.331 & 4860 \\
Static   & 0 & 3.2\% & 0.776 & 0 & 0.194 & 5576 \\
\bottomrule
\end{tabular}
\end{table}

\subsubsection{Robustness}\label{EV_SENS}
We sweep four scenario parameters one at a time, holding the others at
their mainline values ($P_{\text{base}} = 7$\,W, $B^{\max} = 16.6$\,kJ,
$P^{\text{solar}} = 12.2$\,W, arrival probability 0.10).  The platform load
takes every integer value in $[6, 11]$\,W, the battery every integer value
in $[14, 22]$\,kJ, and the panel every integer value in $[11, 18]$\,W,
while the arrival probability runs from 0.1 to 0.7 in steps of 0.1.  The four resulting trends appear in Fig.~\ref{fig:sens}.

The platform-load sweep exposes the 7B feasibility boundary.  Split execution requires $P_{\text{base}}+6.37\leq15$\,W and is therefore feasible only below approximately 8.6\,W.  At 6\,W, RFit remains deployable and leads max-min quality at 0.340.  The nominal 7\,W setting is tighter.  At 8\,W every policy exceeds the SLA, and beyond 9\,W the platform load alone exceeds the approximately 7.8\,W orbit-average harvest.

The battery and panel sweeps reveal the same transition from two directions.  No policy meets the SLA at 14\,kJ.  The minimum compliant capacities are 15\,kJ for ORBIT, 16\,kJ for EMin and Static, and 19\,kJ for RFit.  At 19\,kJ, RFit reaches max-min quality 0.336, compared with 0.296 for ORBIT.  From the supply side, no policy meets the SLA at 11\,W.  ORBIT, EMin, and Static become deployable from 12\,W and remain deployable at 13\,W.

Increasing the arrival probability raises ORBIT's downtime beyond the 5\% SLA after 0.3 and reduces max-min quality for every policy.  At the mainline load, the eclipse-reserve guard blocks 350 of 7923 decision opportunities, or 4.4\%.  This measurement quantifies how often the guard restricts the action set referenced in Assumption~\ref{ass:physical}.  The binding guard also limits the sensitivity to $V$.

\begin{figure}[!t]
\centering
\includegraphics[width=\columnwidth]{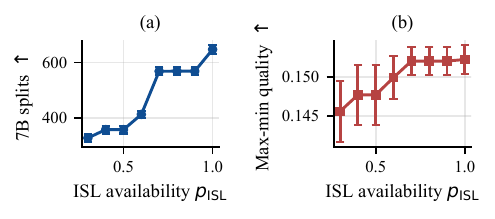}
\caption{Split count and max-min quality as ISL availability decreases.}
\label{fig:isl}
\end{figure}

To stress the handoff constraint~\eqref{C_pipe_isl} beyond the always-connected
chain, we degrade link availability with a per-window duty cycle
$p_{\text{ISL}}$ on top of the real geometry.  The resulting loss of split opportunities is quantified in Fig.~\ref{fig:isl}.  As
availability falls from 1.0 to 0.3, the split count decreases from 1303 to 557 and max-min quality decreases from 0.287 to 0.255.  The loss is concentrated on mountain, the source that depends most strongly on the 7B tier.  Its quality decreases by approximately 0.011 per 100 lost splits on both orbital scenarios.  The larger decline on the mainline follows from approximately seven times more lost splits.  Other sources improve slightly because standalone capacity becomes available.  At high ISL availability, church determines the max-min value because of its model-quality ceiling.  Mountain becomes the limiting source as split opportunities disappear.

We extend the six-source mainline to all 45 RESISC45 classes, with the
per-source arrival rate scaled to $0.10 \times 6/45$, such that the total offered
load matches the mainline.  Before scheduling, the measured quality matrix identifies
36 target-eligible classes for which $\max_m Q_{im}\geq U^{\mathrm{tgt}}=0.30$.
The remaining nine classes cannot meet the common target under any scheduler, and
including them makes raw max-min quality zero for every policy.  We report the target
coverage of $36/45$, the per-source quality quantiles, and max-min quality over this
predefined eligible set.  Max-min quality is retained because it prevents starvation
among feasible sources.  Source-specific targets can be represented by replacing
$U^{\mathrm{tgt}}$ in each quality queue without changing the scheduler structure.

The fine-grained source set restores the fairness differentiation that the
six-source mainline compresses.  Among deployable policies, ORBIT is the only
one that serves every target-eligible class,
with target-eligible-set max-min quality $0.021$ at $V{=}10$ against $0.000$ for both
EMin and Static.  EMin serves every task with the cheapest model.  Consequently,
classes with near-zero 2B accuracy receive no quality.  Static serves
everything with 3B and gives no quality to three target-eligible classes whose 3B
accuracy is at most 0.04, among them the split-dependent
rectangular\_farmland, which ORBIT sustains through the 7B
pipeline.  QMax and RFit reach higher target-eligible-set max-min quality, at 0.092 and 0.039, but remain undeployable with 6.2\% and 5.9\% downtime.  ORBIT's median per-source quality of 0.286 and total quality of 2621
remain below Static's 0.314 and 3777.  These values quantify the fairness-throughput trade-off at
fine granularity.  The six-source finding
that Static led the two non-split deployable baselines (0.194 against EMin's 0.142) does not extend here, since it
required every class to be 3B viable.

\subsubsection{Fairness-Throughput Trade-off}\label{EV_VCONF}
\begin{figure}[!t]
\centering
\includegraphics[width=\columnwidth]{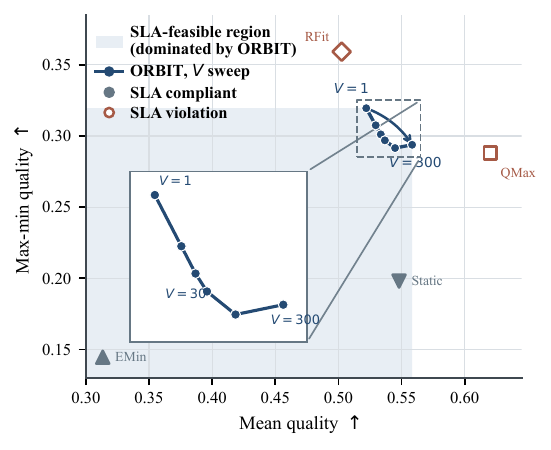}
\caption{Fairness and mean-quality trade-off under staggered eclipse.  Filled markers are SLA-compliant; hollow ones violate the SLA.}
\label{fig:frontier}
\end{figure}

The fairness and throughput trade-off becomes more pronounced under staggered eclipse, as illustrated in Fig.~\ref{fig:frontier}.
As $V$ increases from 1 to 300, ORBIT moves from max-min quality 0.320 toward mean quality 0.558, while total quality rises 7\%.
These points trace a monotone Pareto frontier; the shaded region below it is the set of (mean, max-min) combinations that some SLA-compliant policy achieves or is dominated by.
QMax and RFit push one axis beyond this frontier (QMax to the highest mean 0.621, RFit to the highest max-min 0.359) but exceed the SLA with 5.5\% and 5.2\% downtime and therefore land outside the feasible region.
Total quality increases with $V$, while max-min quality decreases because larger weights favor aggregate throughput.
This range is wider than on the mainline because eclipse-phase diversity creates more feasible service windows.

Max-min quality stays above 0.29 from $V=1$ to $V=30$ and gives up most of its remaining value only at the largest weights.  The knee near $V\approx30$ retains the fairness benefit while total quality already covers a third of its $V=1$--$300$ range.
Under simultaneous eclipse, changing $V$ from 1 to 100 raises total quality by 6\% while max-min quality falls from 0.288 to 0.259.  This limited variation indicates that the eclipse-reserve guard remains the dominant control.
These results support a small $V$ under synchronized eclipse and a moderate $V$ when phase diversity provides scheduling flexibility.

\subsubsection{The Value and Price of Lookahead}\label{EV_MPC}
\begin{figure}[h!]
\centering
\includegraphics[width=\columnwidth]{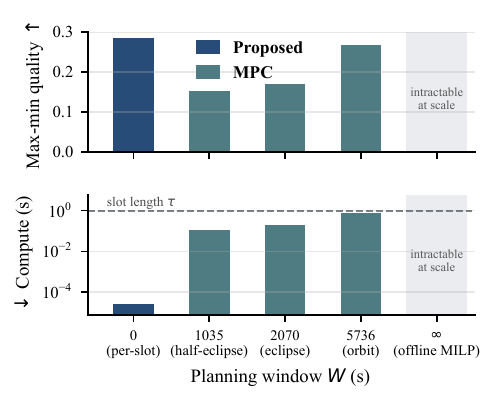}
\caption{Max-min quality (top) and per-decision compute (bottom) versus the MPC lookahead window; the online per-slot rule is $W=0$ and the shaded region marks the offline MILP.}
\label{fig:lookahead}
\end{figure}

The value and computational price of lookahead are compared in Fig.~\ref{fig:lookahead}.
The online per-slot rule (W=0) reaches max-min quality 0.287.
Half-eclipse and eclipse windows fall short, at 0.153 and 0.171.
An orbit window recovers most of the gap, to 0.269, yet still does not match the online rule.  This improvement requires $4.5\times10^{3}$ to $4.5\times10^{4}$ times ORBIT's $27\,\mu$s decision time, with 35\% of orbit-window solves exceeding the 1\,s slot.
The full-information offline MILP (W=$\infty$) is intractable at constellation scale.

Jetson measurements confirm this limit.
All ten sampled orbit-window instances exceed the slot length, with a minimum of 1.59\,s and a mean of 6.7\,s.
The shorter windows exceed the slot on zero of ten and two of ten instances.
Thus, the lookahead that approaches the online rule's fairness is not consistently solvable within the on-orbit decision deadline.

\section{Conclusion}\label{CONC}
%
ORBIT combines profiling-guided deployment and per-slot Lyapunov scheduling for max-min VLM inference over solar-powered LEO constellations.  At a fixed cycle-feasible target, its cycle-level analysis provides an $O(1/V)$ secondary total-quality gap to the best zero-deficit comparator, $O(V)$ backlog, a disturbance margin, and per-slot peak-power feasibility.
On the four-satellite mainline, ORBIT runs the split 7B tier at max-min quality 0.288 and 2.0\% downtime.  It has the highest max-min quality among policies satisfying availability thresholds from 2.0\% up to 6.2\% and reaches the 5\% SLA with less battery capacity than the evaluated baselines.  Orbit-scale lookahead remains less fair and often exceeds the decision deadline.
Future work will study adaptive battery reserves, concurrent constellation scheduling, and prefill-decode separation for long-output workloads under cache-memory and ISL-transfer constraints.

\bibliographystyle{IEEEtran}
\IEEEtriggeratref{30}
\bibliography{r.bib}

\end{document}